# Dynamic catalysis is the opposite of kinetic proofreading

James B Wang[1], Akshit Goyal[2]*, Avi I. Flamholz[1]*

**Abstract**

Whether applied to enzymes or electrochemistry, catalysts must allocate their active sites between substrate binding and product release. In chemical engineering, the Sabatier principle describes limits to reaction rates that arise because of tradeoffs between accumulating bound intermediates and releasing bound products. Recent research showed that driving catalysts out of steady-state, e.g., via an oscillating voltage at a reactive surface, can greatly increase turnover, but models of this “dynamic catalysis” typically describe bulk chemical reactors. Drawing inspiration from stochastic models of kinetic proofreading by enzymes, we show that microscopic catalysts can also perform dynamic catalysis. We develop a model of a stochastic catalyst that achieves turnover enhancement without external oscillatory drive. Turnover enhancement is instead linked to random, uncoordinated conformational transitions of the catalyst. Such catalysts can expend biochemical energy, e.g., as ATP, to improve turnover well above steady-state limits. We further observe a speed-energy tradeoff whereby dynamic operation increases turnover, but at the inevitable cost of increased dissipation via “futile cycling.” Such linkage of turnover enhancement to futile cycling could explain the loose coupling between energy expenditure and mechanical work that has been observed for some motor proteins. Since kinetic proofreading couples energy expenditure to improved catalytic selectivity, we investigated the selectivity of dynamic catalysts. We show that dynamic catalysts expend energy to gain speed but cannot exceed equilibrium limits on selectivity, which is the opposite of kinetic proofreading.

[1] Laboratory of Environmental Microbiology, The Rockefeller University, New York, NY, 10065
[2] International Centre for Theoretical Sciences, Tata Institute of Fundamental Research, Bengaluru 560089, India
(* Contact author: aflamholz@rockefeller.edu)
(* Contact author: akshitg@icts.res.in)

# Introduction

Living systems are not at equilibrium; equilibrium is death. Chemical reactors similarly operate with persistent mass flows and therefore never reach chemical equilibrium. We usually simplify nonequilibrium systems by assuming a steady-state where all system properties are constant in time. However, assuming steady-state places strong constraints on catalyst behavior. This point is best exemplified by the Sabatier principle (Fig. 1), which states that maximum turnover arises when a steady-state catalyst binds its substrate tight enough for catalysis, but also weakly enough to release product (1–3). Specifically, catalyst populations must balance the number of sites binding substrate against the number of sites releasing product (supplementary section 1).

Consider a catalyst that binds a substrate S, converts it to a product P, and releases P (Fig 1A). Since S and P are often chemically similar, changes in the binding of S also affect the binding of P (Fig. 1B). Modifying a catalyst to bind S more tightly, for example by altering its composition, frequently causes it to release P more slowly (2, 4–7). Diagnostic of this Sabatier tradeoff is the “volcano plot” (Fig. 1C), which identifies an optimal binding energy $\Delta G_{bind} = \Delta G^*_{bind}$ that balances substrate binding with product release at steady-state (8, 9). Imbalances in allocation incur turnover penalties, leading to a maximum rate of turnover $J^*_{tot}$.

Recent work in chemical engineering has identified non-steady strategies that increase reaction rates beyond $J^*_{tot}$ (10–17). In this “dynamic catalysis”, reaction surfaces are driven by oscillating binding energies that allow for a period of S binding followed by a period of P release (Fig. 1E). If the oscillation frequency is chosen appropriately, dynamic catalysis can achieve order-of-magnitude rate improvements (16). Importantly, this externally-driven oscillation represents an additional energy cost beyond the energy inputs already driving steady-state reactors.

Such energy investment is a hallmark of biochemical catalysis (18, 19). Central enzymes like ribosomes and RNA polymerases couple their catalytic cycles to sources of chemical energy (20) (e.g., adenosine triphosphate, ATP) and some of this energy is used to boost the selectivity of the catalyzed reaction through proofreading mechanisms (18, 19). ATP coupling permits the enzyme to adopt distinct conformations during the catalytic cycle, which can substantially improve reaction selectivity, e.g., improving the relative rate at which the desired amino acid is incorporated during protein translation (21–25). Since individual states can independently discriminate between correct/incorrect substrates, using energy carriers to adopt distinct catalytic states provides the opportunity to sense and correct errors multiple times. However, models of this “kinetic proofreading” always sacrifice turnover to gain selectivity, suggesting a generic speed-selectivity tradeoff (18, 19, 26).

We were curious if individual enzymes can implement dynamic catalysis through energy coupling mechanisms similar to kinetic proofreading. Notably, the theory of dynamic catalysis was initially developed for macroscopic electrochemical reactors where energy input takes the form of programmed oscillations of electrical potential at the reactive surface (10–12). By contrast, many biological enzymes are coupled to energy sources through the hydrolysis of soluble carrier molecules like ATP (27). We therefore developed a stochastic model of dynamic catalysis that is appropriate to describing enzymes. As detailed below, this model displays energy-coupled rate enhancement even in the absence of external oscillations.

We further describe a complex tradeoff between energy input and speed mediated by ATP-dependent “futile cycling”. Here, futile cycles are chemical reaction cycles that expend chemical energy, but are incapable of performing productive work (e.g., reaction turnover) themselves. We discuss how this observation could explain biochemical observations where diverse motor proteins display a loose coupling of ATP hydrolysis to their mechanochemical cycle (28, 29).

We close by noting that dynamic catalysis couples energy sources to its catalytic cycles differently from kinetic proofreading. To show this, we develop models of enzymes that perform either dynamic catalysis or kinetic proofreading, while still being subject to the Sabatier constraint. Comparing these models shows that dynamic catalysis couples expended energy to reaction speed at the expense of selectivity, while kinetic proofreading traverses selectivity at the expense of speed.

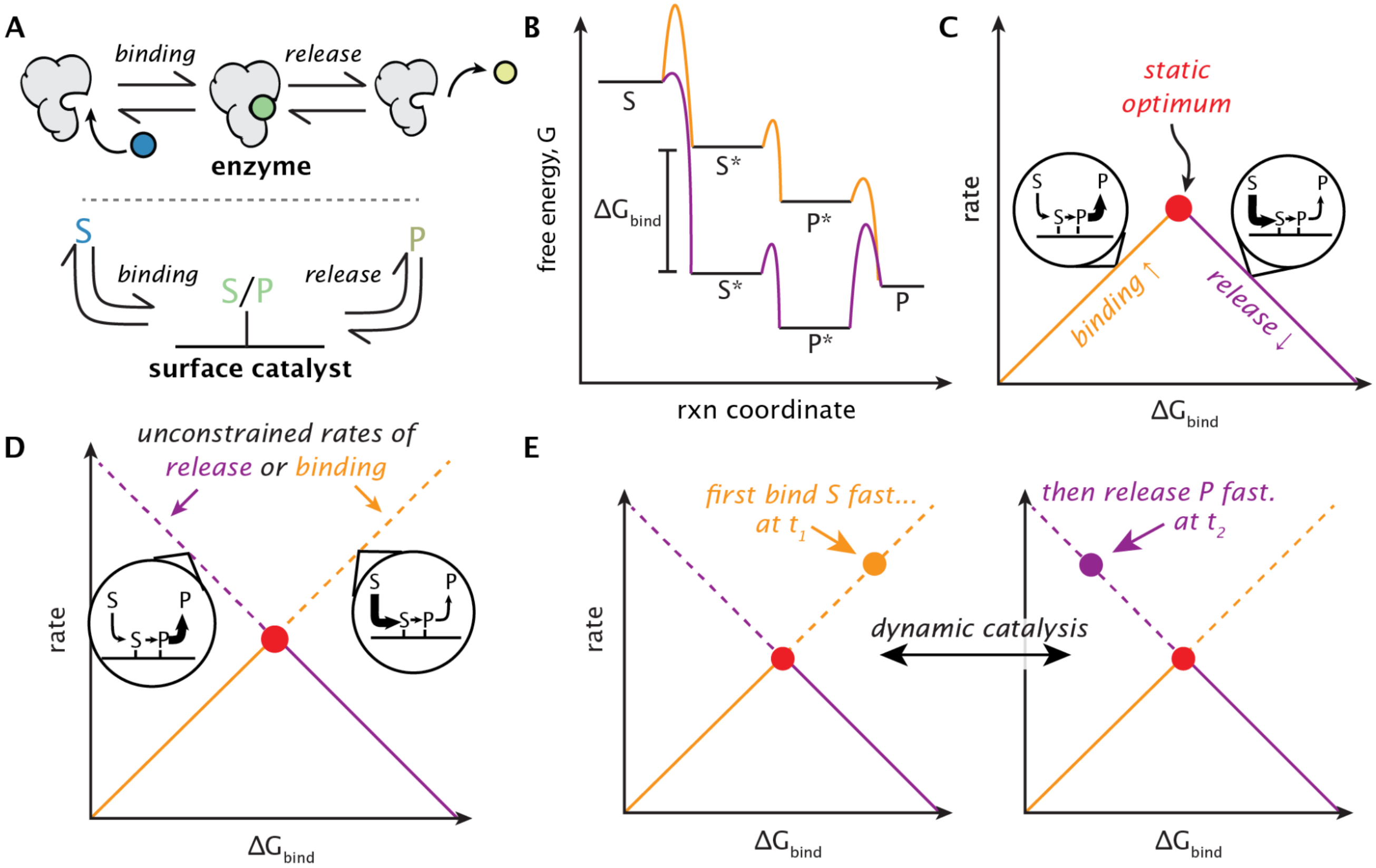

**Figure 1: Static operation limits the turnover of catalysts.** **(A)** Both enzymes (top) and surfaces (bottom) bind substrates S to form reaction intermediates (labeled S* and P* in later panels) that are ultimately converted and released to form product P, completing one catalytic cycle. A catalytic site can bind only one of S, S*, P*, or P at a time, however. **(B)** Since S and P are typically chemically similar, stabilizing their binding by $\Delta G_{bind}$ may increase the rate of S binding, but also decrease the rate of P release. **(C)** The tradeoff between binding and release means that there is an optimal steady state conformation that maximizes turnover of S to P (red point). Away from optimality, binding outpaces unbinding (right inset) or unbinding outpaces binding (left inset). This steady-state limit on turnover is called $J^*_{tot}$ (1). **(D-F)** Dynamic catalysis involves operating a catalyst out of steady-state, which can enable enzymes and reactors to side-step $J^*_{tot}$. **(D)** For a catalyst with a finite number of active sites, the transient rates in the nearly fully bound (purple) or nearly fully unbound (orange) states can greatly exceed the static optimum in panel (C). Dynamic catalysis is a strategy for keeping the system in these transient states by continuous perturbation of $\Delta G_{bind}$, e.g., by applying a voltage at a reactive surface. **(E)** Starting from a mostly unbound state, dynamic catalysts operate with a period of fast binding, accumulating bound intermediates for sufficient time to react. Then, the catalyst is operated with a period of unbinding to release products. By oscillating between the two states at an appropriate frequency, the system achieves a time-averaged rate that is greater than the static optimum.

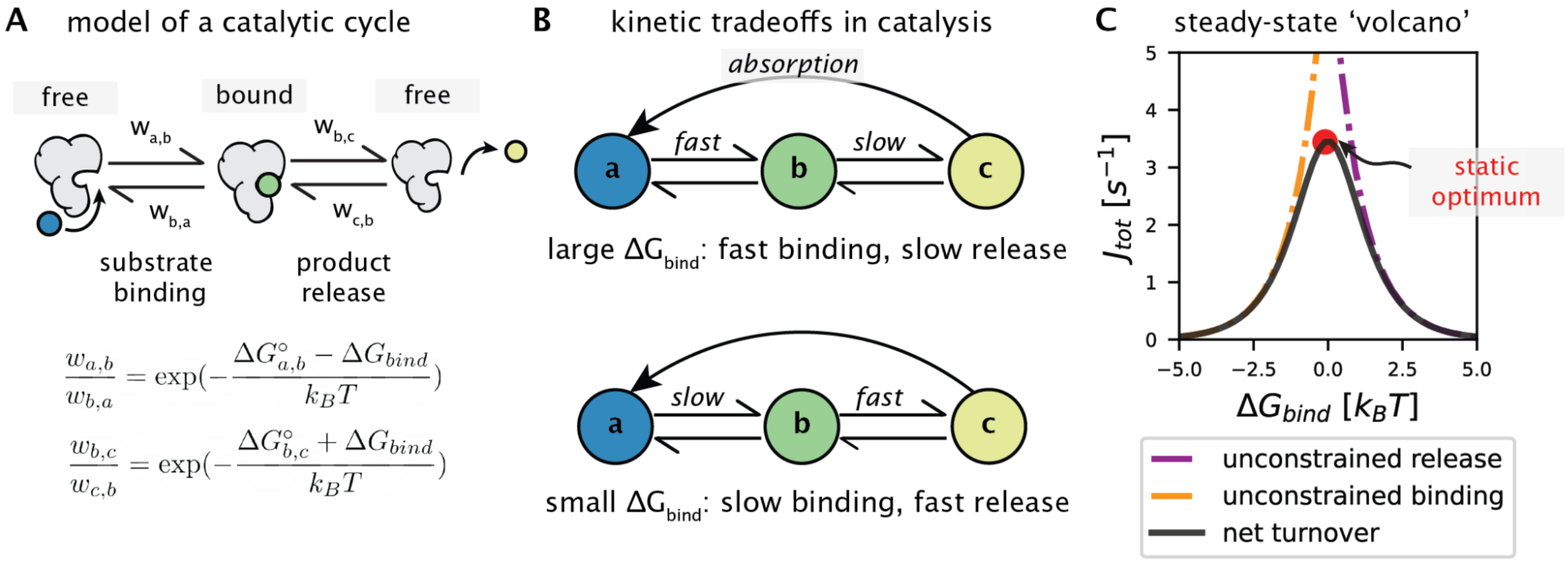

**Figure 2**: **Speed limit of an enzyme subject to a Sabatier tradeoff.** **(A)** Our model of a catalytic cycle is parametrized by the tendency of the catalyst to bind substrates, $w_{a,b}/w_{b,a}$, and release product, $w_{b,c}/w_{c,b}$. Though we’ve diagrammed the model for an enzyme, it could apply to any catalyst that binds substrates to react at an active site. As such, panel **(B)** diagrams the catalytic cycle as an abstract Markov chain, which represents a chemical reaction as a stochastic process. The single-headed absorption arrow models a constant rate of reactant supply and product removal. Substrate binding and product release transitions are represented with half-headed arrows to represent microscopically reversible binding and unbinding events. Rate constants $w_{a,b}$, $w_{b,c}$ are constructed so that faster binding incurs slower release. For example, with large binding energy $\Delta G_{bind}$, binding is fast but unbinding is slow in the top diagram. **(C)** A steady-state of this three state model has a rate of reaction turnover, or speed, that we denote $J_{tot}$. The model displays a static maximum, $J^*_{tot}$, rate akin to the Sabatier limit. This is marked by the red circle at $(\Delta G^*_{bind}, J^*_{tot})$. Dashed lines indicate the transient behavior of the model in the nearly fully bound (purple) or nearly fully unbound (orange) which are modeled using extreme standard state binding energies for the product ($\Delta G^{\circ}_{b,c} = -100\ k_B T$) and substrate ($\Delta G^{\circ}_{a,b} = -100\ k_B T$) respectively. Unless otherwise noted, $\Delta G^{\circ}_{a,b} = \Delta G^{\circ}_{b,c} = -2\ k_B T$, $w_{absorption} = 2 \cdot 10^5\ s^{-1}$, $w_{b,a} = w_{c,b} = 1\ s^{-1}$ in all panels.

# Results

## A speed limit on enzymes subject to the Sabatier tradeoff

Drawing on previous models of biological catalysis, we model the stochastic dynamics of a single catalyst constrained by the Sabatier tradeoff as a Markov chain (see Box 1) (18, 19, 30–32). In this model, we assume a tradeoff between substrate binding and product release that we call the “Sabatier tradeoff.” This assumption is motivated by the intuition that substrate and product are sufficiently similar that tighter substrate binding entails slower product release. Notably, this chemical intuition is applicable to biological catalysis because protein enzymes frequently bind substrates through “handles” (e.g., phosphate groups) that are unchanged by the reaction (2–4, 33). In this section, we describe a three-state model of a single catalyst site subject to a Sabatier tradeoff. We show that this model produces a volcano plot similar to Fig. 1C at steady-state, thus setting a maximum rate of turnover in steady-state conditions.

Our model of a static catalyst (Fig. 2B) features three states: an unbound substrate ($a$, blue), a state with bound intermediate ($b$, green), and a state with unbound product ($c$, yellow). To pass from substrates to products, the enzyme must pass through the intermediate state. We define standard free energies $\Delta G^{\circ}_{a,b}$, $\Delta G^{\circ}_{b,c}$ representing the reaction free energies of the substrate binding step and product unbinding step respectively. For simplicity, we assume that in the intermediate state, the catalyst converts bound substrates to products quickly so the rate-limiting step is either binding of substrate S or release of product P. In supplementary section 4 we show that relaxing this assumption by placing a reaction step between binding and unbinding attenuates the Sabatier tradeoff, but does not qualitatively impact our results.

If S and P are chemically similar, tighter S binding implies slower P release (1, 2). To encode this tradeoff in the model, we also assume that the catalyst binds S and P with the same binding energy, $\Delta G_{bind}$ (Fig. 1B), implying anticorrelated rates of S binding and P release (Figure 2A-B). The effect of this construction is that either binding or unbinding is always rate-limiting (Fig. S2C). Specifically, we set

$$w_{a,b}/w_{b,a} = \exp[-\left(\frac{\Delta G^{\circ}_{a,b} - \Delta G_{bind}}{k_B T}\right)], \quad (3)$$

$$w_{b,c}/w_{c,b} = \exp[-\left(\frac{\Delta G^{\circ}_{b,c} + \Delta G_{bind}}{k_B T}\right)], \quad (4)$$

where $w_{a,b}$ is the rate of S binding and $w_{b,a}$ is the rate of unbinding, and $w_{b,c}$ is the rate of P release and $w_{c,b}$ is the rate of P binding, as marked on Fig. 2A. These equations are easiest to interpret in the limit where the standard free energies and reverse rates are equal (i.e., $\Delta G^{\circ}_{b,c} = \Delta G^{\circ}_{a,b}$ and $w_{c,b} = w_{b,a}$). In this case,

$$w_{a,b}/w_{b,c} = \exp(\frac{2\Delta G_{bind}}{k_B T}) \quad (5)$$

and a larger $\Delta G_{bind}$ increases the ratio $w_{a,b}/w_{b,c}$, meaning that the substrate binding rate $w_{a,b}$ is anticorrelated with the product release rate $w_{b,c}$. The strength of this anticorrelation is given by the binding energy $\Delta G_{bind}$. Thus, by tuning $\Delta G_{bind}$, we can control which of the two steps, binding or release, is faster and which is slower. An enzyme with a large $\Delta G_{bind}$ has fast binding but slow release, and one with a small $\Delta G_{bind}$ has slow binding but fast release (Fig. 2B). In supplementary section 2, we show that across a wide parameter range, either substrate binding or product release will be rate limiting to the reaction.

To enable uninterrupted turnover of substrate to product, we must continuously supply the enzyme with substrate and continuously remove product, which drives the system away from equilibrium. To model this, we add an irreversible “absorption” transition from state *c* to state *a* at substrate supply rate $w_{absorption}$, which breaks detailed balance (Fig. 2B). Thus at steady state, substrate S is converted to product P at a net turnover rate of $J_{tot}$ (34) given by the product of the product removal rate and the steady-state occupancy, $\pi^{*}_{c}$, of the final state, c:

$$J_{tot} = w_{absorption}\pi_c^{*}. \; (6)$$

By measuring turnover as a function of $\Delta G_{bind}$, we observe a clear non-monotonic shape, with a maximum turnover, $J^{*}_{tot}$, at the optimal binding energy $\Delta G^{*}_{bind}$ (Fig. 2C). This non-monotonic curve can be viewed as a stochastic realization of the well-known Sabatier volcano plot in bulk catalysis (8, 9). The simplicity of our model lets us analytically calculate $\Delta G^{*}_{bind}$ and $J^{*}_{tot}$ as a function of the edge weights and standard free energies (supplementary section 2).

Our calculations show that the optimum reflects a perfect balance between the rates of substrate binding and product release. Away from the peak, either binding is too fast compared with release, or vice versa, which leads to a decrease in the overall turnover (unconstrained rates shown as dotted lines in Fig. 2D). So, as long as the enzyme has a fixed binding energy, $\Delta G_{bind}$, there is a limit to the rate at which it can convert S into P (i.e., its speed). We refer to enzymes with fixed $\Delta G_{bind}$ as “static” enzymes. Thus far, we’ve shown that a stochastic realization of a static catalyst constrained by the Sabatier tradeoff has a maximum speed in steady-state.

## A stochastic realization of dynamic catalysis

Having established a stochastic model of a single static enzyme, we next sought to extend it to incorporate dynamic catalysis. Specifically, in contrast to the *static* case with a fixed binding energy, we allowed the catalyst to *dynamically* switch between two distinct binding energies. Biochemically, these two binding energies could correspond to two distinct conformations of the enzyme (Fig. 3A; also see SI section 5 for detailed discussion), which we label $I$ and $II$. We assume that the enzyme switches stochastically between conformations $I$ and $II$ at rates $w_{I,II}$ and $w_{II,I}$ (Fig. 3A). We further assume that conformational switching is driven by energy input in both directions. This can arise from a variety of biochemical implementations, as discussed in supplementary section 3. Thus, changing the kinetics of coupling to external energy sources, e.g., by changing the kinetics of ATP binding in either conformation, permits independent control of $w_{I,II}$ and $w_{II,I}$.

While the static model had 3 states, this dynamic model has two catalyst conformations and 6 states. We represent the dynamic model as a two-layer Markov chain (Fig. 3A) where the top and bottom layers represent distinct conformations and the reaction progresses from left to right in both layers. Note that we assume that conformational switches don’t affect reaction progress, meaning that transitions between layers don’t alter the position along the reaction coordinate. As we discuss in SI Section 9, this assumption is plausible for a variety of enzymes, including processive enzymes like DNA polymerases or AAA ATPases. Note that, while the dynamic model can switch conformations, it is subject to the Sabatier tradeoff in both conformations, as marked in Fig. 2A-B.

Conformational switching allows a dynamic enzyme to exploit the Sabatier tradeoff in a new way. To model a simple realization of this, we assume that the conformations $I$ and $II$ have binding energies that lie on opposite sides of the optimal binding energy $\Delta G^{*}_{bind}$ for the corresponding static enzyme. Specifically, the binding energy of conformation $I$ is $\Delta G_{bind,I} = \Delta G^{*}_{bind} + \epsilon$ while that of conformation $II$ is $\Delta G_{bind, II} = \Delta G^*_{bind} - \epsilon$ . Thus, $\epsilon$ measures the extent to which the dynamic enzyme deviates from the optimal binding energy $\Delta G^*_{bind}$ of the corresponding static enzyme. We may equivalently interpret $\epsilon$ as a stochastic analog of the amplitude of oscillations during bulk dynamic catalysis (31).

We choose $\epsilon > 0$ so that $\Delta G_{bind, I}$ is large in conformation $I$, corresponding to fast substrate binding and slow product release (notice the fast-slow path on the top of Fig. 3C). Because of this choice, the enzyme has low binding energy $\Delta G_{bind, II}$ in confirmation $II$, corresponding to slow binding and fast release (slow-fast path on the bottom of Fig. 3C). As we will see, these two different paths permit a dynamic enzyme to exploit the fast steps associated with each conformation, creating a new “fast-fast” path which overcomes static speed limits (green path in Fig. 3C).

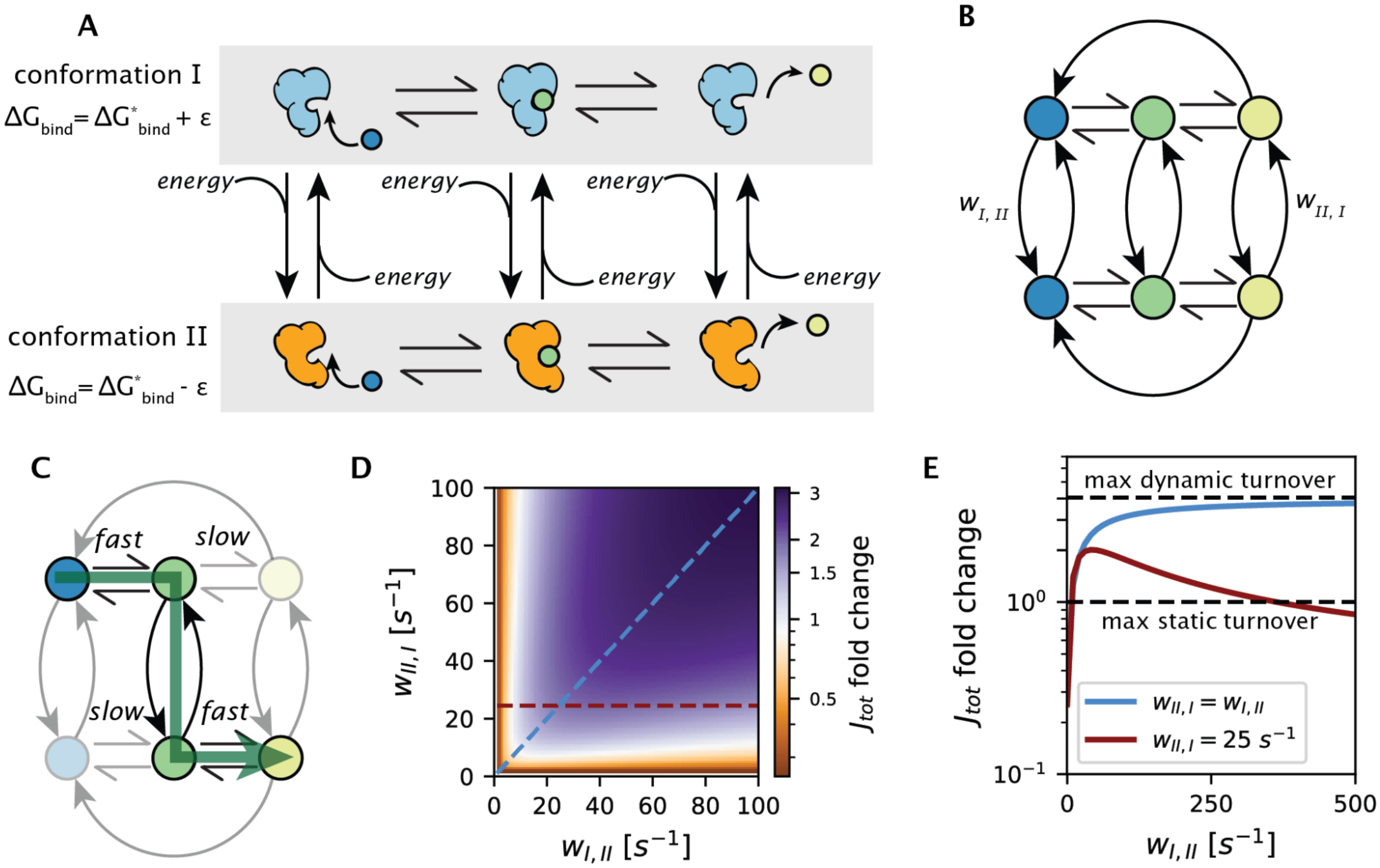

**Figure 3: Conformational switches permit stochastic dynamic catalysis to overcome static speed limits.** **(A)** The stochastic dynamic model involves a catalyst that switches between two conformations colored in blue and orange. Conformations are perturbed from each other by a total amplitude $2\epsilon$. Switching requires the investment of free energy, e.g., from ATP. Conformational transitions are indicated with single-headed arrows to indicate net irreversibility; these transitions violate microscopic reversibility. **(B)** Catalyst conformations are modeled as different layers on the Markov chain. All transitions between the layers have rate constants $w_{I,II}$, $w_{II,I}$ that depend on energy expenditure. Since the reaction can progress in either layer, there are two absorption arrows representing turnover. **(C)** Both conformations are subject to the Sabatier tradeoff, but in opposing directions. The top layer is adept at binding substrate but releases product slowly, while the bottom layer is adept at releasing product but binds substrate slowly. Optimal dynamic catalysts exploit the ‘fast-fast’ path annotated in green and avoid slow transitions. **(D)** When rate constants for conformational switching are equal ($w_{I,II} = w_{II,I}$, blue), turnover improves monotonically with increasing $w_{I,II}$. When switching rates are asymmetric switching (red), there is nonmonotonic behavior whose optimum is derived in supplementary section 3. **(E)** Heatmaps display the fold-improvement in turnover as a function of the transition rates between catalyst conformations, $w_{I,II}, w_{II,I}$. Blue dashed line marks $w_{I,II} = w_{II,I}$, corresponding to the blue trace in (D)**.** The red dashed line marks $w_{II,I} = 25\ s^{-1}$, corresponding to the red trace in (D). Unless otherwise noted, $\Delta G^{\circ}_{a,b} = \Delta G^{\circ}_{b,c} = -2\ k_B T$, $w_{absorption} = 2 \cdot 10^5\ s^{-1}$, $w_{b,a} = w_{c,b} = 1\ s^{-1}$ in all panels.

## Stochastic dynamic catalysis can overcome static speed limits

In this section, we show that stochastic switching between conformations permits dynamic enzymes to exceed the speed limit imposed on a cognate static enzyme. To show this, we consider the construction described above where the dynamic enzyme switches between two conformations characterized by binding energies that differ by $2\epsilon$.

When $\epsilon$ is sufficiently large, the dynamic model can achieve speeds substantially exceeding the fastest turnover rate achieved by the corresponding static enzyme, $J^*_{tot}$ (Fig. 3D, see supplementary section 3 for detail). This arises because conformational switches permit a dynamic catalyst to exploit the “fast-fast” path diagrammed in Figure 3C. In a typical trajectory, the substrate S might bind the enzyme in conformation $I$, where it can rapidly transition to the bound state. Then, while it waits for slow release, the system can switch to conformation $II$, where conversion and product release are rapid (Fig. 3C, green path).

Simulations revealed that turnover increases do not require fine-tuning of conformational switching rates. Instead, we found a wide region in the space of switching rates $(w_{I,II}, w_{II,I})$ that displayed substantial fold-increases in speed above the static limit of $J^*_{tot}$ (purple regions of Fig. 3D). Importantly, both conformational transitions were required to achieve this speed enhancement. If either transition was substantially slowed, we observed a dramatic decrease in speed to values well below the static limit (orange regions in Fig. 3D). This behavior recapitulates theoretical work on dynamic catalysis in reactor systems, which showed that turnover is impaired at low oscillation frequencies and unbalanced duty cycles, which are akin to low transition rates when $w_{I,II} = w_{II,I}$ or unbalanced transition rates $w_{I,II} \ll w_{II,I}$ in our stochastic model (10, 17).

To illustrate these regimes, we plotted turnover $J_{tot}$ against $w_{I,II}$ in two cases. In the first case, we set $w_{I,II} = w_{II,I}$ and observed monotonic increases in reaction rate until saturation (blue lines in Fig. 3D, 3E, analytical calculations in supplementary section 3). By contrast, when $w_{II,I}$ was held fixed while allowing $w_{I,II}$ to vary, we observed nonmonotonic behavior in $J_{tot}$ (red lines in Fig. 3D and 3E). This nonmonotonic behavior was robust to the fixed value of $w_{II,I}$ used (Fig. S3C). In supplementary section 3, we analytically derive the turnover-maximizing transition rates in both symmetric and asymmetric switching regimes. Our results recover the behavior of bulk simulations which find an optimal duty cycle when an oscillatory voltage is applied to a surface catalyst (17). Our model therefore demonstrates that dynamic catalysis, which was previously addressed in bulk (10–17), may be implemented by stochastic catalysts like protein enzymes (32).

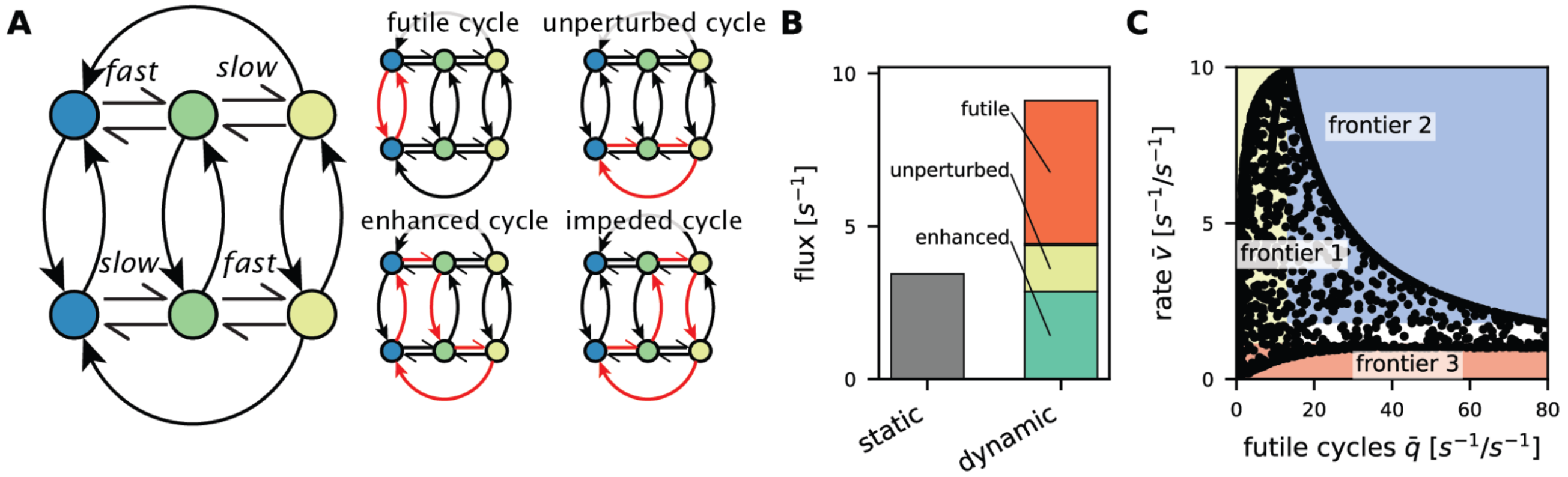

**Figure 4: Decomposing reaction flux into cycles exposes the costs and benefits of dynamic catalysis. (A)** Probability flux in the model can be attributed to individual cycles, some of which are “productive” in that they convert substrate into product. Productive cycles are subdivided into unperturbed, enhanced, or impeded cycles as explained in the text. We call cycles that don’t convert substrate to product “futile cycles.” Panel **(B)** shows the result of cycle flux attribution for a dynamic catalyst with $w_{I,II} = w_{II,I} = 25\ s^{-1}$ and the cognate static catalyst. Flux through productive cycles exceeds the total flux in the static case (grey bar on left), but at the cost of substantial futile cycling (red bar). Enhanced cycle flux is in green and unperturbed cycle flux is in light green, while impeded cycles contributed negligibly in this model instantiation. **(C)** We used a genetic algorithm to explore the allowed behaviors of this 6 state model with prescribed limits on switching rates and $\epsilon$. For each model instantiation we calculated $\bar{v}$, the speed improvement over a static speed limit, and $\bar{q}$, the average number of futile cycles per turnover. This calculation revealed three frontiers of dynamic operation as discussed in the text. In this calculation $w_{I,II}$, $w_{II,I}$ were sampled from $[10^{-3}, 10^{3}]$ $s^{-1}$, and $\epsilon$ was sampled from $[0, 3]\ k_B T$. Unless otherwise noted, $\Delta G^{\circ}_{a,b} = \Delta G^{\circ}_{b,c} = -2\ k_B T$, $w_{absorption} = 2 \cdot 10^{5}\ s^{-1}$, $w_{b,a} = w_{c,b} = 1\ s^{-1}$ in all panels.

## Futile cycling both enables and limits speed enhancement

We next sought to understand the mechanisms underlying dynamic rate enhancement and ascertain their associated costs. To achieve this, we applied the matrix tree theorem to decompose total turnover into individual cycles in the full Markov graph defining our model (35, 36), see supplementary section 5 for detail).

Our calculations revealed 11 fundamental cycles that affect the speed of a dynamic enzyme (Fig. S7). Note that the static enzyme, by contrast, has only one such cycle. For dynamic enzymes, only cycles that contain an absorption transition can contribute to turnover, as absorption transitions mark the release of product and recovery of a free enzyme competent for substrate binding. These productive cycles could be divided further into three types: (i) “unperturbed” cycles, which lack conformational transitions and are confined to a single layer in Fig. 4A, (ii) “enhanced” cycles, which involve conformational switches to exploit the “fast-fast” path, and (iii) “impeded” cycles, which switch conformations but in the “wrong” direction, instead taking the “slow-slow” path. The remaining cycles generate no product and we therefore refer to them as “futile cycles.”

To understand how each of these cycles contributes to total turnover, we computed their individual fluxes in a configuration where the speed of the dynamic catalyst exceeds the cognate static enzyme (Fig. 4B, see Methods for detail). Our decomposition showed that a significant fraction (65%) of the productive cycle flux was carried by enhanced cycles. For a static enzyme, by contrast, all the productive flux is carried by a single unperturbed cycle. In the example given in Fig. 4B, the flux carried by enhanced cycles of the dynamic enzyme nearly matched the total turnover flux of the corresponding static enzyme. This demonstrated that a dynamic enzyme can beat the static speed limit by exploiting enhanced cycles that follow the “fast-fast” path.

While enhanced cycles can increase overall reaction speed, we noticed that they are also accompanied by a large flux in unproductive futile cycles (Fig. 4B, red bar). For example, achieving a tenfold enhancement in turnover requires roughly fifteen futile cycles per turnover in Fig. 4C. Yet, futile cycling is necessary to beat static speed limits. This can be understood by noticing that accessing the “fast-fast” requires conformational transitions, which are stochastic and can occur in both directions. This result suggests that unproductive dissipation by futile cycling is the inevitable cost of turnover enhancement by stochastic dynamic catalysis.

## Emergent speed-energy correlations during stochastic dynamic catalysis

Though futile cycling is required for rate enhancement by dynamic catalysis, we nevertheless expect that excessive futile cycling would limit net turnover $J_{tot}$, as is the case for other biochemical systems (37–40). To investigate this, we measured the relationship between speed and futile cycling flux across a wide range of underlying kinetic parameters. For each set of parameters, we computed two quantities: (i) the speed, normalized to the static maximum as $\bar{v} = J_{tot}/J^{*}_{tot}$, which measures the fold-improvement over the static optimum, and (ii) the average number of futile cycles per successful turnover $\bar{q} = J_{futile}/J_{tot}$ (see Methods).

We identified three distinct frontiers in the $(\bar{q}, \bar{v})$ phase space. In the green region of Figure 4C the maximum speed achievable (maximum $\bar{v}$) increases with additional futile cycling $\bar{q}$. This trend exhibited diminishing returns as indicated by saturation of $\bar{v}$ at near $\bar{q} \approx 15$ in Figure 4C. We therefore find that a wide range of parameters enable stochastic dynamic catalysts to exploit futile cycles to enhance speed, indicating that apparently non-productive cycles may not be “futile” in general. Beyond a critical value of $\bar{q}$, we observed a different frontier where increased futile cycling reduces further turnover. This second frontier is marked by the blue region in Figure 4C and is consistent with our prior expectation that excessive futile cycling will negatively impact turnover. Interestingly, we also found a third frontier, which is marked in red in Figure 4C. This frontier represents the minimum speed achievable with a given futile cycling level. The shape of these frontiers depends on $\Delta G^{\circ}_{a,b}, \Delta G^{\circ}_{b,c}$ as shown in Figure S9 and discussed in supplementary section 6. Taken together, these emergent frontiers capture the complex interplay between futile cycling and speed enhancement in stochastic dynamic enzymes.

## Futile cycling could explain the loose coupling of dissipation to work in some mechanoenzymes

Various mechanochemical enzymes use the energy of ATP hydrolysis to perform mechanical work, e.g., dragging cargo along a protein filament (41, 42) or pulling DNA through a pore (43). Though these mechanoenzymes are diverse in sequence and structure, they may be compared in their coupling ratios, i.e., the number of ATP molecules hydrolyzed per mechanical advance. In tight coupling schemes the amount of mechanical work per unit ATP hydrolysis can be calculated from the structure of the complex (44). For instance, the structures of kinesin motors and microtubule filaments imply an 8nm step per ATP hydrolysis cycle, as has been measured (41, 42, 45, 46). By contrast, measurements suggest a loose coupling for AAA ATPases including the bacterial unfoldase ClpX and mammalian unfoldase VCP (28, 29, 47–49).

As discussed above, our model of a microscopic dynamic catalyst suggests that ATP-coupled futile cycling could serve a functional role by enabling faster reaction turnover. In the context of a processive enzyme, this would manifest in an apparently loose coupling where ATP hydrolysis rates per advance exceed the value calculated from structure alone. Figure S11 presents simulations of a mechanochemical enzyme subject to the Sabatier tradeoff, highlighting that loose coupling permits rates of progress well beyond those achievable for an equivalent tight coupling scheme (see See supplementary section 7 for mathematical detail). While excess ATP expenditure is commonly presented as wasteful (50), stochastic dynamic catalysis suggests a mechanism by which apparently excessive energy expenditures are actually used to accelerate reactions.

## Dynamic catalysis and kinetic proofreading harbor distinct tradeoffs

Dynamic catalysis uses energy to improve turnover (10, 11) while kinetic proofreading expends energy to improve reaction selectivity in discriminating between “right” and “wrong” substrates (22–26, 51). This suggests that there are two distinct and orthogonal modes of energy-driven catalysis: ones tuned for speed, and ones tuned for selectivity. To quantitatively investigate this proposition, we developed comparable Markov models of both phenomena derived from the six-state model diagrammed in Fig. 3B. Doing so required us to extend the six state model to include “right” and “wrong” substrates, producing the 10-state model in Fig. 5A. In this diagram, the rightward path (green) corresponds to turnover of the “right” substrate, R, while the leftward path (red) corresponds to turnover of the “wrong” substrate, W. Both of these pathways exhibit the Sabatier tradeoff between substrate binding and product release.

In addition to correct ($J_R$) and incorrect ($J_W$) reaction speeds, we refer to a dimensionless measure of selectivity $\eta = J_R/J_W$, which allows us to measure the selectivity of dynamic catalysts. Catalysts with $\eta = 1$ have no selectivity and catalyze both right and wrong substrates at the same rate, while catalysts with high selectivity $\eta > 1$ turn over R faster than W.

As in our development of dynamic catalysis, we began by considering the static catalyst, which has five states and 1 layer (Fig. S12). Though R and W have different binding energies in this model (binding energy difference $\Delta\Delta G$) simulations of this static model showed that these two reaction pathways have aligned volcano plots, meaning that the turnover-maximizing binding energy $\Delta G^*_{bind}$ is the same for both substrates. However, we found that the static speed optimum for R ($J^*_R$) differed for the static speed optimum for W ($J^*_W$); $J^*_R \neq J_W^*$. In supplementary section 8, we show analytically that this is due to competitive inhibition between the right and wrong substrates. These results demonstrate that static enzymes have maximum speeds $J_{tot}^*$ and a maximum selectivity $\eta^*$, which we found to be $\approx e^{\Delta\Delta G}$ (verified with simulations in Fig. S12). We therefore find that the binding energy difference between right and wrong substrates limits the selectivity of static enzymes.

To enable dynamic operation, we allowed the catalyst to adopt two conformations, resulting in a 10-state model with two layers (Fig. 5A). As in Fig. 3B, layers represent different conformations and are individually subject to the Sabatier tradeoff between substrate binding and product release.

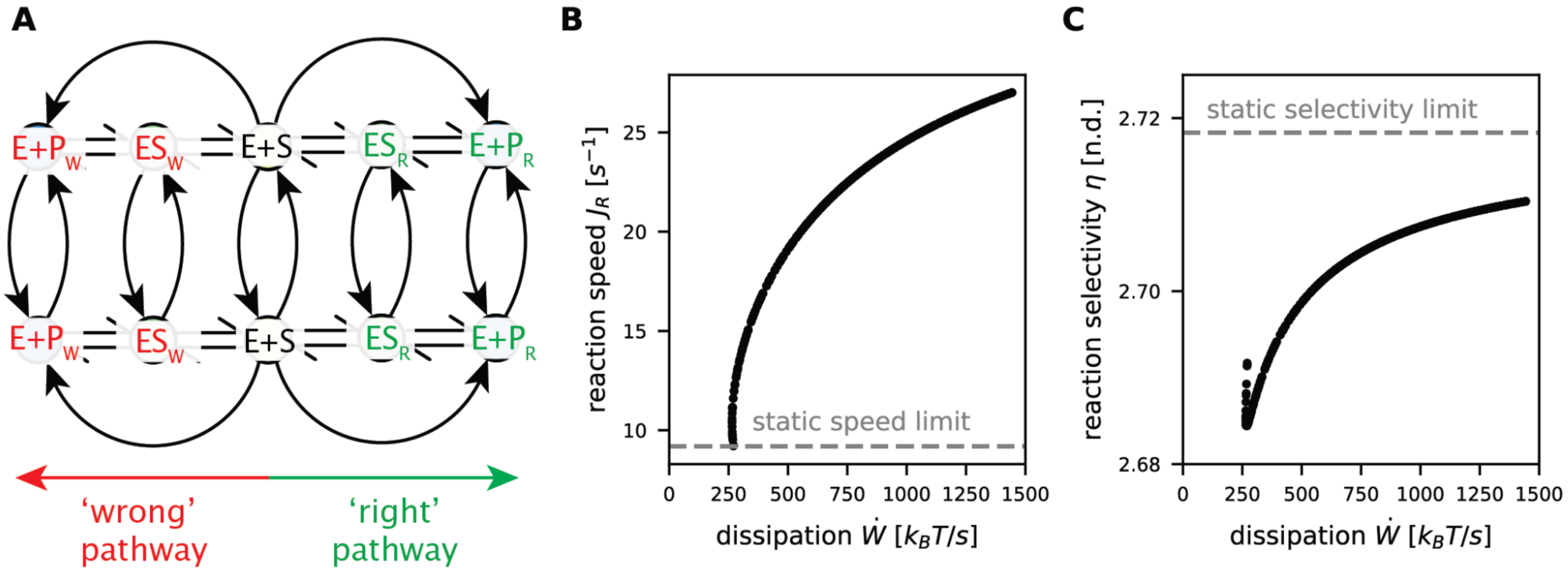

**Figure 5: Dynamic catalysis uses energy to overcome static speed limits, but cannot improve on selectivity.** **(A)** A Markov model of a selective catalyst constrained by the Sabatier tradeoff. From the substrate nodes ($E + S$, center), reactions can proceed towards the right (green annotated nodes) or wrong (red annotated nodes) pathway. As in Fig. 3, conformational changes are implemented as different layers on the Markov chain. **(B)** Increased energy dissipation allows for reaction turnover far in excess of the static speed limit, $J_{tot}^*$, meaning that dynamic catalysis spends energy on reaction rate acceleration. **(C)** Dynamic catalysis displays mild selectivity gains with increasing energy dissipation, but selectivity $\eta$ remains upper-bounded by the static selectivity limit $\eta^*$. In all simulations, $\Delta G^\circ_R = \Delta G^\circ_W = 4k_BT$, but $\Delta\Delta G_{bind} = 1\,k_BT$ between correct and incorrect substrates. $w_{I,II} = w_{II,I} = 100$ $s^{-1}$, and $\epsilon$ was sampled from [0, 3]. $w_{absorption} = 2 \cdot 10^5\,s^{-1}$, $w_{b,a} = w_{c,b} = 1\,s^{-1}$ in all panels.

To understand how energy investment affects speed and selectivity, we considered model variants with different rates of energy dissipation $\dot{W}$ and computed their selectivity $\eta$ and speed $J_{tot}$ (see Methods). As in Figures 3-4, we found that speed can exceed static limits, with many configurations having $J_{tot}/J_{tot}^* > 1$ (Fig. 5B). However, selectivity was always upper-bounded by the static limit, with all model configurations have $\eta/\eta^* \leq 1$ (Fig. 5C, see supplementary section 9D for detail). These results establish that dynamic catalysis primarily uses energy to exceed static speed limits at the cost of lower selectivity. Notably, some model configurations achieve high speed without any penalty to selectivity (i.e., $\eta/\eta^* \approx 1$ ).

This behavior stands in stark contrast to kinetic proofreading enzymes, which expend energy to overcome equilibrium selectivity limits (18, 19), but sacrifice speed in the process (26). This suggested to us that dynamic catalysis and kinetic proofreading comprise two distinct classes of energy-driven catalysis.

To establish this quantitatively, we developed a Markov model of an enzyme that performs kinetic proofreading while still being subject to the Sabatier tradeoff between substrate binding and product release. This allowed us to compare the speed and selectivity of both classes of enzymes. Briefly, to model kinetic proofreading, we were forced to modify our 10-state model by (i) explicitly incorporating conformational transitions as irreversible discriminatory “checkpoints” from substrate to product, and (ii) including stochastic unbinding events during intermediate states that reset the enzyme to the free state without product formation (see supplementary section 9D). Note that there are other schemes for modeling kinetic proofreading, and we expect all of them to share the same qualitative behavior (see supplementary section 9D for detail).

These modifications were sufficient to impart proofreading behavior as evidenced by the model’s ability to overcome static selectivity limits at the cost of significantly reduced speed (compare the orange region to the static speed limit in Fig. 6). Increasing energy expenditure enabled these proofreading enzymes to further improve selectivity but at the cost of even lower speed. This confirms that even Sabatier-constrained proofreading enzymes can use energy to beat selectivity limits at the cost of speed.

Plotting the speed and selectivity of both enzyme classes over a wide range of parameters reveals that the two mechanisms are distinct and orthogonal modes of energy expenditure in catalysis (Fig. 6). Dynamic catalysts use energy to beat static speed limits but cannot beat static selectivity limits. Kinetic proofreading enzymes, by contrast, use energy to beat static selectivity limits at the cost of significantly reduced speed. In this sense, dynamic catalysis can be viewed as the opposite of kinetic proofreading.

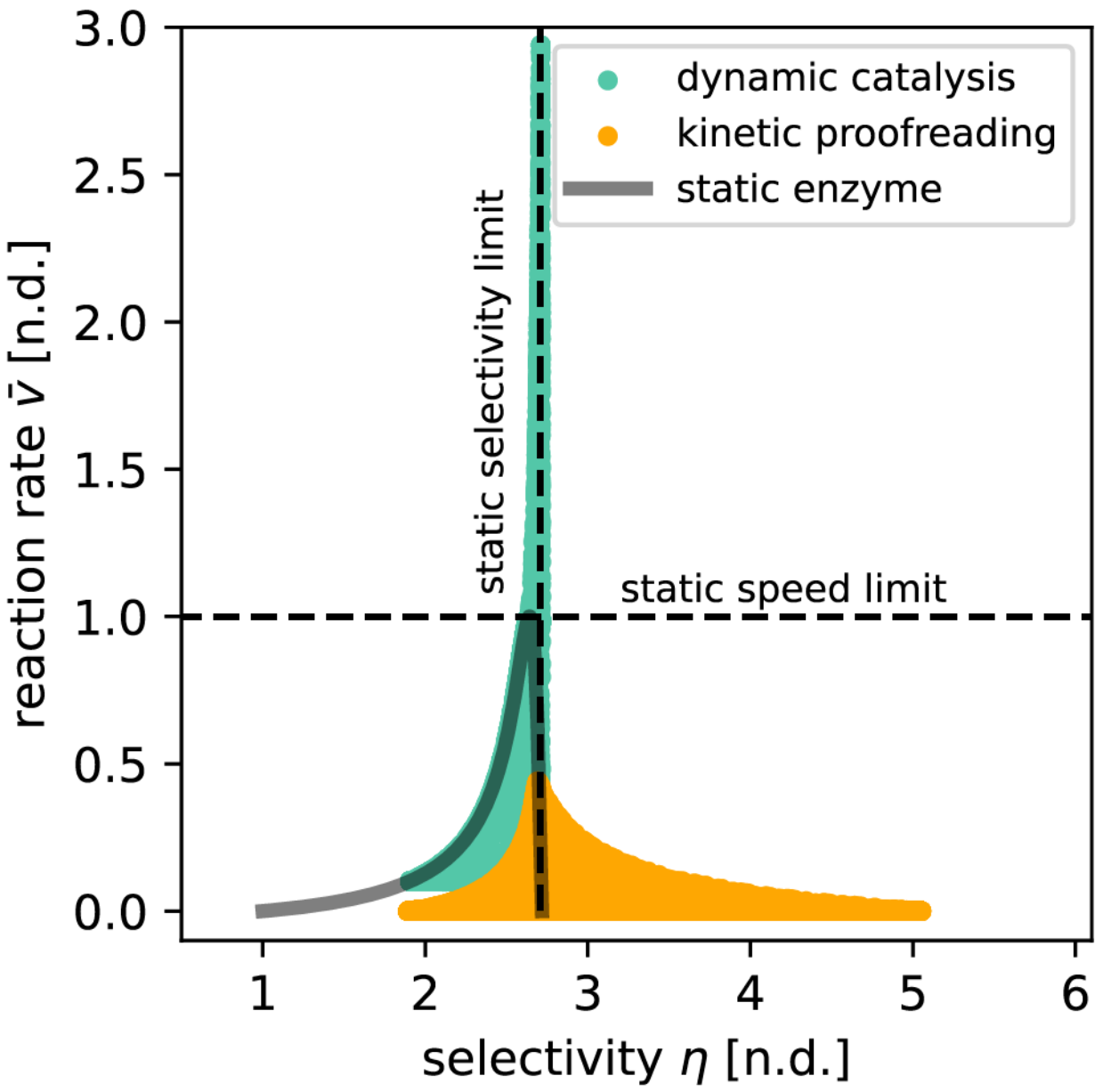

**Figure 6: Dynamic catalysis is the opposite of kinetic proofreading.** The 10-state models depicted in Fig. 5A can be modified to engage in dynamic catalysis (teal) or kinetic proofreading (orange). The grey 2-D curve depicts the allowed behavior of the cognate 1-layer, 5-state model (see Methods for detail). Static speed and selectivity limits are marked by dashed black lines. In dynamic catalysis, energy expenditure enables turnover increases at no cost to selectivity (i.e., the teal region touches the vertical dashed line). In kinetic proofreading, by contrast, energy is used to increase selectivity at substantial cost to turnover. Here, $\bar{v}$ refers to right substrate speedup over static turnover maxima. In all simulations, $\Delta G^{\circ}_{R} = \Delta G^{\circ}_{W} = 4k_BT$, but $\Delta\Delta G_{bind} = 1\,k_BT$ between correct and incorrect substrates. $w_{I,II}$, $w_{II,I}$ were sampled from $[10^{-3}, 10^{2}]$ $s^{-1}$, and $\epsilon$ was sampled from $[0, 3]$ $k_BT$. $w_{absorption} = 2 \cdot 10^{5}\,s^{-1}$, $w_{b,a} = w_{c,b} = 1\,s^{-1}$.

# Discussion

Kinetic proofreading was first described by Hopfield and Ninio in the 1970s (18, 19) and provided a conceptual resolution to a fundamental challenge in biology. Cells live in noisy environments, but many biological processes demand high selectivity. For example, genome replication must proceed accurately to produce viable progeny and gene sequences must be preserved during transcription and translation to avoid protein defects. To counter chemical fluctuations, the cell invests additional energy in proofreading.

However, selectivity is not the only goal. Biochemical mechanisms must also enable fast catalysis and rapid information transmission (52). Yet, kinetic proofreading inherently slows reactions by adding delays that allow for the release of non-cognate substrates (18, 19). In these schemes, therefore, selectivity imposes a steep penalty on turnover (26). Hopfield’s model, for example, requires that the enzyme-substrate complex equilibrate in each chemical state to maximize selectivity. Hence, each proofreading cycle incurs a rate penalty of approximately one equilibration timescale. Though the extent of this tradeoff can be modulated by modifying Hopfield and Ninio's original schemes (26), no known models of kinetic proofreading permit rate enhancement unless additional constraints are present, e.g., stalling (51).

Independently of biophysicists, chemists and chemical engineers have long focused on speed as a measure of reaction performance. The Sabatier tradeoff is one example of a chemical ‘scaling relation,’ whereby the energies of reaction intermediates are related to each other, e.g., requiring anti-correlated rates of substrate binding and product release in the case considered here. Such scaling relations have also been considered by biochemists and can limit reaction speed and selectivity for biological catalysts as well (2, 3, 53). Dynamic catalysis subverts the Sabatier tradeoff by varying binding energies over the reaction cycle. While dynamic catalysis was developed for bulk, macroscopic reactors (10, 11, 17), we showed here that it can be implemented by a stochastic catalyst conceptualized as a discrete Markov chain, a formalism commonly used to describe protein enzymes (18, 19, 34, 35, 54–57). This conceptualization allows us to apply mathematical tools like the matrix tree theorem to assess the contribution of distinct catalytic cycles and understand their role in rate enhancement (Fig. 4B). These tools are commonly used in biological physics but should find wider applications in chemical engineering (32).

By applying the matrix tree theorem, we showed that non-productive cycles are required for turnover enhancement in our stochastic model of dynamic catalysis (Fig. 4). Such “futile cycles” result in energy expenditures that appear excessive, yet are nonetheless necessary for fast turnover. This result suggests a potential biological function for excess ATP hydrolysis, which has been measured for some mechanochemical enzymes, e.g., certain AAA ATPases (28, 41, 43).

While futile cycles are required for dynamic catalysis, they are disallowed in kinetic proofreading, where energy-coupled steps have no cognate reverse reaction (18, 19, 26). Indeed, by building comparable 10-state models of kinetic proofreading and dynamic catalysis (Fig. 5) we found that this distinction is essential for proofreading (Fig. S15). So how did energy-coupled enzymes like the ribosome come to be both fast and specific? The ribosome’s catalytic cycle is quite complex and has several energy-coupled steps (58). While we restricted ourselves to relatively small networks here (10 states or fewer), it is possible that larger networks could perform both kinetic proofreading and dynamic catalysis. Indeed, mutant *E. coli* ribosomes were recently shown to exhibit increased selectivity without any speed penalty, suggesting that a more complex model is needed to understand the rate and selectivity of protein synthesis (59).

Dynamic catalysis therefore complements kinetic proofreading as a mechanism for using energy coupling to overcome limits on catalysis in biological and chemical systems. In the face of fundamental constraints on reaction rates, dynamic catalysis offers a mechanism by which enzymes could improve reaction throughput. The shared interests of chemical engineers and biophysicists in studying reaction speed, selectivity, and energy efficiency invites a collaborative study of catalytic performance. While it is difficult to quantify energy coupling at the single molecule scale, analysis of processivity at limiting ATP concentrations has been used to understand the energy coupling of molecular motors like kinesins (41). Such approaches could be used to measure the couplings for mechanochemical enzymes like AAA ATPases or ribosomes to understand whether rate acceleration via futile cycling helps explain their behavior. In parallel, contemporary approaches to electron microscopy data can be used to understand the mechanochemical cycle and identify structural transitions associated with it (60). These tools can help us identify enzyme conformations that implement the energy-coupled cycles required for turnover enhancements. Ultimately, efforts like these will help us understand how both living and engineered systems can evade equilibration.

# Methods

## Steady-state solutions of Markov Chains

A matrix form arises from Equation 2 by defining the probability vector $\bar{\pi} \in \mathbb{R}^N$ among $N$ states. $\bar{\pi}$ has a cognate transition matrix $\mathbf{L}$ arraying weight $w_{i,j}$ in matrix element $L_{j,i}$. Weights of Markov chains have equivalent interpretations as rate constants of chemical reactions (55). Diagonal elements $L_{i,i} = -\sum_{j \neq i} L_{j,i}$, enforcing that $\mathbf{L}$'s columns sum to zero. The steady-state vector of occupancy probabilities, $\pi^*$, is found by solving

$$\mathbf{L}\bar{\pi}^* = \bar{0}, \ \sum_i \pi_i = 1 \ (7).$$

Simulations were done in Python using Numpy. When possible, analytical expressions were derived using Mathematica. When applicable, reverse rates of microscopically reversible reactions were set to $1\ s^{-1}$, e.g. $w_{b,a}$ in Figure 2A.

## Cycle matrix tree theorem

The matrix tree theorem establishes steady-state Markov chain occupancies in the language of their constituent spanning trees. Spanning trees are subchains of the Markov chain where (i) all vertices in the Markov chain are involved in the subchain and (ii) the addition of one more edge in the Markov chain would create a cycle and violate the tree definition. Additionally, a directed spanning tree can be rooted at a vertex $i$, in which the edges of the tree are directed towards $i$. The Matrix Tree Theorem states,

$$\pi_i = \frac{\sum\limits_{t \in \text{ trees rooted at } i} \left( \prod\limits_{i-\text{directed edge } j \in t} w_j \right)}{\sum\limits_i \left( \sum\limits_{t \in \text{ trees rooted at } i} \left( \prod\limits_{i-\text{directed edge } j \in t} w_j \right) \right)} \ (8)$$

Intuitively, the numerator of Eq. 8 states that the state probabilities may be obtained by summing over its probability influxes. The denominator of Eq. 8 is the normalization constant which enforces that $\sum_i \pi_i = 1$. Solving Eq. 8 is equivalent to solving Eq. 7 (Fig. S4).

An equivalent version of the matrix tree theorem exists for cycle fluxes instead of vertex probabilities. The intuition behind the cyclic version is similar, though the proof proceeds differently. At steady-state, one can consider a graphical transformation where the cycle under consideration is constricted into a single vertex $i'$. Then, one applies a modified matrix tree theorem for Markov cycle $\kappa$,

$$J_\kappa = \frac{\prod\limits_{\text{edge } j \in \kappa} w_j \left( \sum\limits_{t \in \text{trees with root } i'} \left( \prod\limits_{i'-\text{directed edge } j \in t} w_j \right) \right)}{\sum\limits_i \left( \sum\limits_{t \in \text{ trees rooted at } i} \left( \prod\limits_{i-\text{directed edge } j \in t} w_j \right) \right)} \ (9)$$

One can then compute cycle fluxes among specific categories (see supplementary section 5, Figure S7, Figure S8). For example, the futile cycling flux $J_{futile}$ measures the contributions of all futile cycles, e.g. $J_{futile} = \sum_{i \in futile\ cycles} J_i$. Implementations of the cyclic matrix tree theorem were performed in Python with the networkx package.

## Phase space construction

The boundary sampling algorithm implemented is similar to that in Martinez-Corral *et al* (61). In brief, from an initial discretized boundary of a phase space, parameter sets are systematically sampled to extend the boundary. Then, for each point on the boundary, a target point is chosen outside the boundary and parameters are again sampled to approach the target point. The algorithm is repeated and is assumed to converge when the phase space boundary ceases to advance after a number of iterations. In constructing phase spaces, we chose to run each phase space for 20 iterations of the algorithm, which was sufficient to observe no visible change in boundary behavior.

For all phase spaces, parameters $(w_{I,II}, w_{II,I}, \epsilon)$ were sampled to construct the $(\bar{v}, \bar{q})$, $(\bar{v}, \eta)$, $(\bar{q}, \eta)$, $(\bar{v}, \Delta W)$ and $(\eta, \Delta W)$ phase spaces, if applicable. $\bar{v} = J_R/J^*_R$ is the fold-improvement in right substrate turnover over static catalyst optima. $\bar{q} = J_{futile}/J_R$ is the average number of futile cycles incurred per right substrate turnover. $\eta = J_R/J_W$ is the number of correct product turnovers per wrong product turnover. $\Delta W = k_B T log(w_{I,II}/w_{II,I})$ is an energetic measure of the net reversibility of the energy-driven catalyst conformational change. For the six-state model, the dynamic speed $J_{tot}$ and its static optima $J^*_{tot}$ was used instead of $J_R$ and $J^*_R$ because the six-state model cannot be selective. Then, $(w_{I,II}, w_{II,I}, \epsilon)$ parameters corresponding to the phase space were aggregated and used to construct phase spaces of interest.

When calculating the phase space of the static, 5-state enzyme in Figure 6, we kept parameters associated with the reaction thermodynamics $(w_{b_R,a_R}, w_{b_W,a_W}, w_{c_R,b_R}, w_{c_W,b_W}, \Delta G^\circ_{a_R,b_R}, \Delta G^\circ_{a_W,b_W}, \Delta G^\circ_{b_R,c_R}, \Delta G^\circ_{b_W,c_W}, \Delta\Delta G_{bind})$ fixed, and only varied the binding energy $\Delta G_{bind}$. Therefore, the phase space of the static enzyme in Figure 6 is constrained to a 2-D plane.

## Dissipation Calculations

Dissipation measures the entropy production rate of a Markov chain satisfying microscopic reversibility (62). However, because we assume that energy-driven conformational changes are highly irreversible, we cannot adequately account for irreversible, futile cycling behavior. Consequently, we added a heuristic measure of futile cycling to Equation 10,

$$\dot{W} = \sum_{i,j \neq i} k_B T (w_{i,j}\pi_i - w_{j,i}\pi_j) \log(\frac{w_{i,j}}{w_{j,i}}) + P \cdot J_{futile} \ (10),$$

where $P$ is a fixed energy cost of operating a futile cycle (e.g. $2$ ATP). Equation 11 was used to generate Figs. 5B and 5C, with $P = 100\ kJ/mol = 40\ k_B T$ corresponding to hydrolysis of $2$ ATP under physiological conditions (20). To observe simple trends, we removed all absorption transitions from our dissipation calculation and only varied $\epsilon$. Calculations were performed in Python using Numpy.

## Data, Materials, and Software Availability

Source code for models and analyses are available on GitHub (https://github.com/Flamholz-Lab/diagram_dynamic_metabolism_v2). All other data are included in the manuscript and/or supporting information.

## Acknowledgments

We are grateful to R. Phillips, J. Owen, V. Galstyan, and the members of the Flamholz lab for useful discussions and to N. Dahan, A. Murugan, M. Gomez, and J. McDonald for comments on the manuscript. J.B.W. acknowledges financial support from the National Science Foundation Graduate Research Fellowship (grant number DGE-2439608). A.G. acknowledges support from the DAE under project no. RTI4001, an Ashok and Gita Vaish Junior Researcher Award, the Centre for Artificial Learning and Intelligence for Biological Research and Education, ICTS-TIFR, as well as the National Institute for Theory and Mathematics in Biology through the National Science Foundation (grant number DMS-2235451) and the Simons Foundation (grant number MP-TMPS-00005320). A.I.F. acknowledges financial support from the Robertson Foundation, the Burroughs Wellcome Fund, and the Irma T. Hirschl/Monique Weill-Caulier Trusts. This research was supported in part by grant NSF PHY-2309135 to the Kavli Institute for Theoretical Physics (KITP) and the Gordon and Betty Moore Foundation Grant No. 2019.02.

## Author contributions

All authors designed research, performed research, contributed new reagents/analytic tools and analyzed data; and all authors wrote the paper.

## Competing interests

The authors declare no competing interest.

### Box 1: Markov chains as models of catalysis

Markovian systems are “memoryless” models whose next state depends only on the current one. Since we think about catalytic mechanisms as having intermediate steps whose chemical identity determines subsequent steps, it is natural to treat them as Markovian. Directed graphs can encode Markov chains: vertices represent the state of reactants (S or P) and catalyst (e.g., enzyme E) and an edges $(i, j)$ mark transitions from state *i* to state *j*. In Figure 2B, the state *b* represents a bound reaction intermediate (green ball in Fig. 2A) and the transition between state $a$ (free substrate) and $b$ (intermediate bound) marks the binding of substrate and its conversion to the intermediate.

In Markov graphs, edges have weights $w_{i,j}$ which give transition rates in units of $s^{-1}$. The “absorption” transition marked in Fig. 2B moves the system from product release (state *c*) back to a state competent for substrate binding (state *a*). The steady-state probability of occupying state $a$ is called $\pi_a$ and a random walk from $a$ to $c$ and back to $a$ denotes a full reaction cycle. Since these models consider probability flow, not flows of mass or concentration, one should take care in converting weights to and from kinetic constants in different units, as discussed below. Such abstract models can describe many catalytic schemes, e.g., sites on a reactive surface or a protein enzyme, highlighting the fundamental similarity of these catalysts.

If the total concentration of S, P, and E are known, one can transform occupancies into concentrations (see supplementary section 1.A). We can therefore impose chemical equilibrium (i.e., $[P]/[S] = K_{eq}$), a non-equilibrium steady-state, or, by providing an appropriate external source of energy, persistent non-steady states in a Markov model of catalysis.

Chemical equilibrium satisfies detailed balance, which requires $w_{i,j}\pi_i = w_{j,i}\pi_j$ for all pairs of states $(i, j)$. In equilibrium, there is no net probability flow and $w_{i,j}/w_{j,i} = \pi_j/\pi_i = \exp(-\frac{\Delta G^{\circ}_{i,j}}{k_B T})$. Here $\Delta G^{\circ}_{i,j}$ is the standard free energy of the reaction step, which measures the free energy of $i \rightarrow j$ transition in a reference condition. For rate constants to be compatible with the equilibrium constant $K_{eq}$, we enforce

$$\frac{w_{i,j}}{w_{j,i}} = \exp(-\frac{\Delta G^{\circ}_{i,j}}{k_B T}) = K_{eq}. \quad (1)$$

The time-evolution of Markov probabilities is described by the Master equation, which is a set of ordinary differential equations that sum inflows and outflows of probability like mass and energy balances. For a state $i$,

$$\frac{d\pi_i}{dt} = \sum_j w_{j,i}\pi_j - \sum_k w_{i,k}\pi_i \quad (2)$$

At steady-state, calculating the turnover flux through the absorption arrow is most simply done by assuming steady-state ($\frac{d\pi_i}{dt} = 0$) and solving for the steady-state occupancy of state $c$, $\pi^*_c$. The turnover flux $J_{tot} = w_{absorption} \cdot \pi^*_c$.

# Supporting Information for

## Dynamic Catalysis is the Opposite of Kinetic Proofreading

**James B Wang, Akshit Goyal, Avi I. Flamholz**

**Avi I. Flamholz.**
**E-mail: aflamholz@rockefeller.edu**
**Akshit Goyal.**
**E-mail: akshitg@icts.res.in**

### This PDF file includes:

Figs. S1 to S16
SI References

# Contents

# 1. The Sabatier principle at steady-state

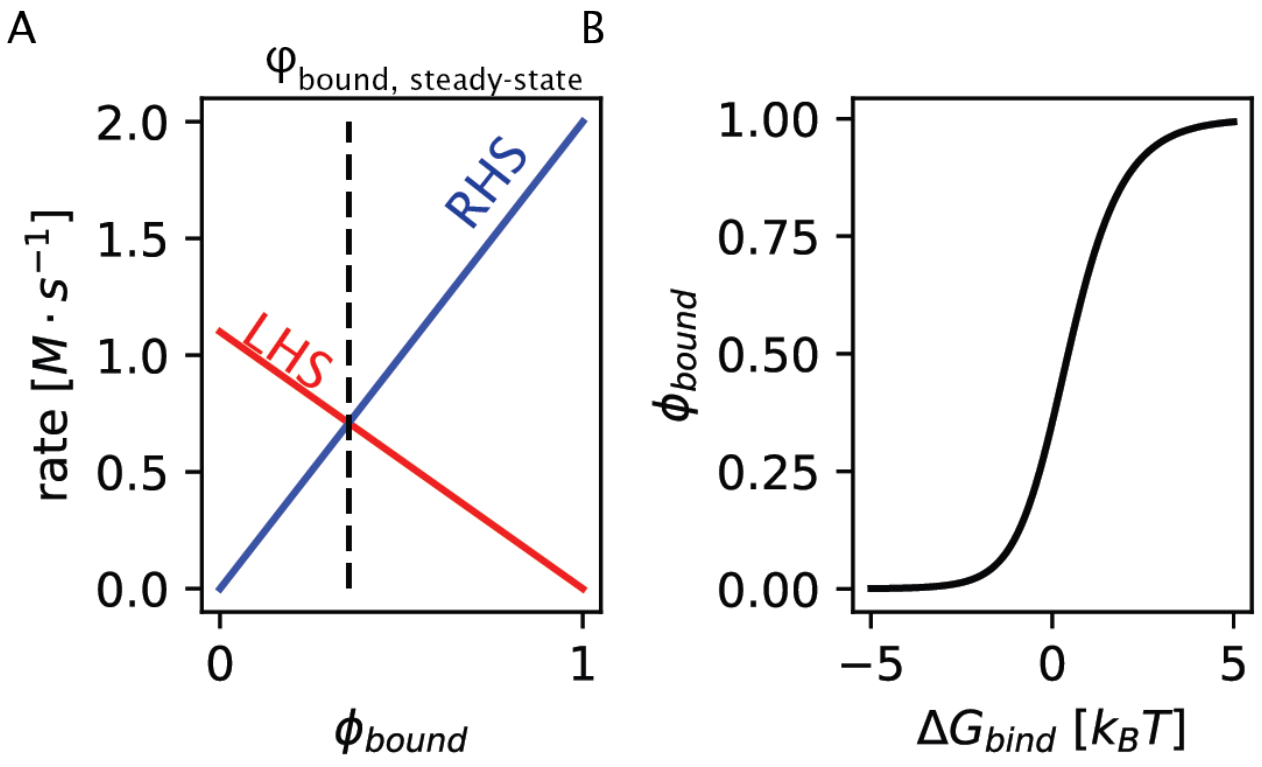

**Fig. S1. The Sabatier tradeoff allocates sites between substrate binding and product release. (A)** demonstrates the principle of active site allocation according to Eq. (5). At steady-state, the fraction of bound catalyst sites $\phi_{bound,\ steady-state}$ is governed by the intersection of the LHS, representing binding rates of free catalyst sites, and the RHS, representing unbinding rates of occupied catalyst sites. **(B)** demonstrates a one-to-one correspondence between the bound fraction of catalyst sites $\phi_{bound}$ and the binding energy of the catalyst $\Delta G_{\text{bind}}$. Modulating $\Delta G_{\text{bind}}$ equivalently tunes the steady-state catalyst site occupancies. $k_{-1} = k_{-2} = 1\ s^{-1}, [\text{S}] = 1, [\text{P}] = 0.1.$

We begin by considering an ensemble of free catalyst sites ($*$) that bind substrates and release products:

$$* ^{+} \text{S} \underset{\text{k}_{-1}}{\overset{\text{k}_1}{\rightleftharpoons}} \text{S}*/\text{P}* \underset{\text{k}_{-2}}{\overset{\text{k}_2}{\rightleftharpoons}} * ^{+} \text{P} \tag{[1]}$$

We have assumed that substrate and product interconvert so quickly on the catalyst so as to be indistinguishable in chemical state (pseudo-equilibrium of $\text{S}* \leftrightarrow \text{P}*$). One can write rate laws for each of the chemical reaction steps in Eq. (1) (Eq. (2)),

$$\frac{d[\text{S}*/\text{P}*]}{dt} = k_1[\text{S}][*] + k_{-2}[\text{P}][*] - (k_{-1} + k_2)[\text{S}*/\text{P}*]. \tag{[2]}$$

Here, $k_1$ and $k_{-2}$ are rate constants in units of $M^{-1} \cdot s^{-1}$ and $k_{-1}$ and $k_2$ are rate constants in units of $s^{-1}$. We note that for this example, we fix the substrate concentration $[\text{S}]$ and the product concentration $[\text{P}]$. The rate of reaction $r$, with units of $M \cdot s^{-1}$, is proportional to $[\text{S}*/\text{P}*]$ by the desorption rate constant $k_2$, i.e. $r = k_2[\text{S}*/\text{P}*]$.

Enforcing a total, conserved amount of catalyst $[*]_{total}$, we apply a catalyst conservation law to the reaction (Eq. (3)),

$$[*]_{total} = [*] + [\text{S}*/\text{P}*]. \tag{[3]}$$

Rearranging by (i) substituting Eq. (3) into Eq. (2) and (ii) assuming steady-state (i.e. $d[\text{S}*/\text{P}*]/dt = 0$) yields Eq. (4),

$$0 = (k_1[\text{S}] + k_{-2}[\text{P}])[*] - (k_{-1} + k_2)([*]_{total} - [*]). \tag{[4]}$$

Dividing by $[*]_{total}$, and defining the bound fraction $\phi_{\text{bound}} = 1 - [*]/[*]_{total}$,

$$(k_1[\text{S}] + k_{-2}[\text{P}])(1 - \phi_{\text{bound}}) = (k_{-1} + k_2)\phi_{\text{bound}}. \tag{[5]}$$

There is a geometric interpretation of Eq. (5), diagrammed in Figure S1A (1). The parameters $(k_1, k_2, k_{-1}, k_{-2})$ determine the slopes of Eq. (5)'s LHS and RHS's dependences on $\phi_{bound}$. Because both sides of the equation have units of rate $s^{-1}$, one may interpret each side of Eq. (5) as being rate processes. Specifically, the LHS is the rate of substrate and product binding, whereas the RHS is the rate of substrate and product release. The intersection of those two lines gives the steady-state catalyst bound fraction, determining the allocation of total catalyst between free sites and bound sites.

We now consider the special case where the binding rates and the unbinding rates are anticorrelated as with the Sabatier tradeoff (2). We define a similar anti-correlation between substrate binding and product release as in the main text, with concentrations measured in units of the standard concentration,

$$k_1 = k_{-1} \exp(\Delta G_{\text{bind}}/k_B T) \tag{6}$$

$$k_2 = k_{-2} \exp(-\Delta G_{\text{bind}}/k_B T). \tag{7}$$

Notably, when we invoke Eq. (6) and Eq. (7), we invoke the Bell-Evans-Polanyi principle, which states that the kinetics of the reaction are intrinsically related to the thermodynamic energy difference between reactant and product states (3, 4). Such assumptions have been validated for a wide range of reactions (5–8). Substituting into Eq. (5),

$$(k_{-1} \exp(\Delta G_{\text{bind}}/k_B T)[\text{S}] + k_{-2}[\text{P}])(1 - \phi_{\text{bound}}) = (k_{-1} + k_{-2} \exp(-\Delta G_{\text{bind}}/k_B T))\phi_{\text{bound}}. \tag{8}$$

We solve for $\phi_{bound}$,

$$\phi_{\text{bound}} = \frac{(k_{-1} \exp(\Delta G_{\text{bind}}/k_B T)[\text{S}] + k_{-2}[\text{P}])}{(k_{-1} \exp(\Delta G_{\text{bind}}/k_B T)[\text{S}] + k_{-2}[\text{P}]) + (k_{-1} + k_{-2} \exp(-\Delta G_{\text{bind}}/k_B T))}. \tag{9}$$

Figure S1B shows that $\Delta G_{\text{bind}}$ acts to monotonically adjust the steady-state allocation of catalyst between free sites that can bind substrate and bound sites that can release product. The Sabatier tradeoff, therefore, implies that there are constraints on catalyst site allocation that give rise to fundamental limits on reaction rates.

**A. Recovery of bulk behavior from stochastic equations.** Chemical concentrations in biology and the probabilities of Markov chains have a one-to-one correspondence. To illustrate, we use Eq. (1)'s reaction scheme, reproducing similar work by Jangid, Chaudhury, and Kolomeisky for catalytic systems (9).

First, we reinterpret Eq. (8) for a single catalyst site. In doing so, we must reconceptualize the concept of the bound fraction, since the catalyst site is either bound or not. By contrast, the bulk bound fraction $\phi_{\text{bound}}$ may take any continuous value from $[0, 1]$. Instead, we define an analogous measure $\pi_{\text{bound}}$, which measures the fraction of time ($t_{\text{bound}}$) that the single site spends in its bound state versus its unbound state over an infinitely long observation period $t_{\text{total}}$,

$$\pi_{\text{bound}} = \lim_{t_{\text{total}} \to \infty} \frac{t_{\text{bound}}}{t_{\text{total}}} = \phi_{\text{bound}}. \tag{10}$$

Eq. (10) assumes the ergodic hypothesis (10). The ergodic hypothesis states that time-averaged behavior of a single-particle trajectory is equal to the behavior of an ensemble of identical particles. For many chemical reactions with reversible transitions, the ergodic hypothesis is safe to make.

The time-averaged probability $\pi_{\text{bound}}$ is consistent with a Markov chain formulation (10–12). Therefore, we have successfully encoded a bulk chemical state (bound concentrations of catalyst) from a stochastic parametrization (time fraction spent bound in a single catalyst site). One may similarly move from a stochastic parametrization to a bulk parametrization by using Eq. (10).

In the remainder of this section, we discuss the qualitative correspondence between the absorption arrows in main text Figure 2B, used to break detailed balance, and the assumption used in Eq. (2) to observe net rates. In the main text, we use absorption arrows to adjust overall reaction rates in the network, but keep species concentrations $\pi_i$ free to vary. By contrast, in this simple example, we break detailed balance by assuming that the concentrations of substrate $[\text{S}]$ and product $[\text{P}]$ are fixed, which allows us to calculate rates of reaction.

When compared to bulk models, using absorption arrows is similar to modeling full chemical reactors, where volumetric inflows may be adjusted, but concentrations of species in the reactor are free to vary (13). By contrast, assuming constant concentrations is standard in modeling microkinetic phenomena, where it is assumed that the turnover of reaction will not appreciably affect bulk concentrations of species (7).

## 2. Derivation of Sabatier volcano peak in the Markov model

For the three-state model of catalyst steady-states, the form of $\mathbf{L}$ in Eq. 7 in the main text is,

$$\mathbf{L} = \begin{bmatrix} -w_{a,b} & w_{b,a} & w_{\text{absorption}} \\ w_{a,b} & -w_{b,a} - w_{b,c} & w_{c,b} \\ 0 & w_{b,c} & -w_{c,b} - w_{\text{absorption}} \end{bmatrix}. \tag*{[11]}$$

Substituting main text Equations 3 and 4 for $w_{a,b}$ and $w_{b,c}$ and solving main text Equation 7 leads to Eq. (12) for $\bar{\pi}$:

$$\bar{\pi} = \begin{pmatrix} \pi_a \\ \pi_b \\ \pi_c \end{pmatrix} = \begin{pmatrix} \frac{w_{b,a}(w_{c,b}+w_{\text{absorption}})e^{\Delta G_{\text{bind}}/k_BT}+w_{c,b}w_{\text{absorption}}e^{-\Delta G_{b,c}^{\circ}/k_BT}}{w_{b,a}e^{\Delta G_{\text{bind}}/k_BT}\left(w_{c,b}\left(e^{-\frac{\Delta G_{a,b}^{\circ}+\Delta G_{b,c}^{\circ}}{k_BT}}+e^{-\frac{\Delta G_{a,b}^{\circ}-\Delta G_{\text{bind}}}{k_BT}}+1\right)+w_{\text{absorption}}\left(e^{-\frac{\Delta G_{a,b}^{\circ}-\Delta G_{\text{bind}}}{k_BT}}+1\right)\right)+w_{c,b}w_{\text{absorption}}e^{-\Delta G_{b,c}^{\circ}/k_BT}} \\ \frac{w_{b,a}(w_{c,b}+w_{\text{absorption}})e^{-\frac{\Delta G_{a,b}^{\circ}-2\Delta G_{\text{bind}}}{k_BT}}}{w_{b,a}e^{\Delta G_{\text{bind}}/k_BT}\left(w_{c,b}\left(e^{-\frac{\Delta G_{a,b}^{\circ}+\Delta G_{b,c}^{\circ}}{k_BT}}+e^{-\frac{\Delta G_{a,b}^{\circ}-\Delta G_{\text{bind}}}{k_BT}}+1\right)+w_{\text{absorption}}\left(e^{-\frac{\Delta G_{a,b}^{\circ}-\Delta G_{\text{bind}}}{k_BT}}+1\right)\right)+w_{c,b}w_{\text{absorption}}e^{-\Delta G_{b,c}^{\circ}/k_BT}} \\ \frac{w_{b,a}w_{c,b}e^{-\frac{\Delta G_{a,b}^{\circ}+\Delta G_{b,c}^{\circ}-\Delta G_{\text{bind}}}{k_BT}}}{w_{b,a}e^{\Delta G_{\text{bind}}/k_BT}\left(w_{c,b}\left(e^{-\frac{\Delta G_{a,b}^{\circ}+\Delta G_{b,c}^{\circ}}{k_BT}}+e^{-\frac{\Delta G_{a,b}^{\circ}-\Delta G_{\text{bind}}}{k_BT}}+1\right)+w_{\text{absorption}}\left(e^{-\frac{\Delta G_{a,b}^{\circ}-\Delta G_{\text{bind}}}{k_BT}}+1\right)\right)+w_{c,b}w_{\text{absorption}}e^{-\Delta G_{b,c}^{\circ}/k_BT}} \end{pmatrix}. \tag*{[12]}$$

Because the turnover at steady state is proportional to $\pi_c$, it suffices to maximize $\pi_c$ with respect to $\Delta G_{\text{bind}}$. Indeed, using Eq. (12)'s expression for $\pi_c$ to compute turnover is equivalent to directly solving main text Equation 7 (Figure S2A). Taking the derivative gives,

$$\frac{\partial \pi_c}{\partial \Delta G_{\text{bind}}} = -\frac{w_{b,a}w_{c,b}e^{-\frac{\Delta G_{a,b}^{\circ}+\Delta G_{b,c}^{\circ}-\Delta G_{\text{bind}}}{k_BT}}\left(w_{b,a}(w_{c,b}+w_{\text{absorption}})e^{-\frac{\Delta G_{a,b}^{\circ}-2\Delta G_{\text{bind}}}{k_BT}}-w_{c,b}w_{\text{absorption}}e^{-\Delta G_{b,c}^{\circ}/k_BT}\right)}{k_BT\left(w_{b,a}e^{+\Delta G_{\text{bind}}/k_BT}\left(w_{c,b}\left(e^{-\frac{\Delta G_{a,b}^{\circ}+\Delta G_{b,c}^{\circ}}{k_BT}}+e^{-\frac{\Delta G_{a,b}^{\circ}-\Delta G_{\text{bind}}}{k_BT}}+1\right)+w_{\text{absorption}}\left(e^{-\frac{\Delta G_{a,b}^{\circ}-\Delta G_{\text{bind}}}{k_BT}}+1\right)\right)+w_{c,b}w_{\text{absorption}}e^{-\Delta G_{b,c}^{\circ}/k_BT}\right)^2}. \tag*{[13]}$$

Extrema of $\pi_c$ are found when $\partial \pi_c/\partial \Delta G_{\text{bind}} = 0$. This is satisfied by $\Delta G^*_{bind}$, which is

$$\Delta G^*_{\text{bind}} = \frac{1}{2}\left(-k_BT \log\left(\frac{w_{b,a}w_{c,b} + w_{b,a}w_{\text{absorption}}}{w_{c,b}w_{\text{absorption}}}\right) + \Delta G_{a,b}^{\circ} - \Delta G_{b,c}^{\circ}\right). \tag*{[14]}$$

Evaluating $\partial^2 \pi_c/\partial(\Delta G_{\text{bind}})^2$ at $\Delta G^*_{bind}$ gives the concavity of $\pi_c$ and allows us to determine if $\Delta G^*_{bind}$ is a local maximum or minimum. When $\partial^2 \pi_c/\partial(\Delta G_{\text{bind}})^2 < 0$, $\Delta G^*_{bind}$ is the local maximum's binding energy. Substitution into (i) $\pi_c$'s expression in Eq. (12) and (ii) into main text Equation 6 gives the maximally allowed steady-state turnover $J^*_{tot}$,

$$J^*_{tot} = \frac{w_{c,b}w_{\text{absorption}}\sqrt{\frac{w_{b,a}(w_{c,b}+w_{\text{absorption}})}{w_{c,b}w_{\text{absorption}}}}e^{-\frac{\Delta G_{a,b}^{\circ}+\Delta G_{b,c}^{\circ}}{k_BT}}}{w_{\text{absorption}}\left(\sqrt{\frac{w_{b,a}(w_{c,b}+w_{\text{absorption}})}{w_{c,b}w_{\text{absorption}}}}+2e^{-\frac{\Delta G_{a,b}^{\circ}+\Delta G_{b,c}^{\circ}}{2k_BT}}\right)+w_{c,b}\left(\sqrt{\frac{w_{b,a}(w_{c,b}+w_{\text{absorption}})}{w_{c,b}w_{\text{absorption}}}}e^{-\frac{\Delta G_{a,b}^{\circ}+\Delta G_{b,c}^{\circ}}{k_BT}}+\sqrt{\frac{w_{b,a}(w_{c,b}+w_{\text{absorption}})}{w_{c,b}w_{\text{absorption}}}}+2e^{-\frac{\Delta G_{a,b}^{\circ}+\Delta G_{b,c}^{\circ}}{2k_BT}}\right)} \tag*{[15]}$$

One may take the limits of Eq. (15) as $w_{\text{absorption}}$ goes to 0 and to $\infty$,

$$\lim_{w_{absorption} \to 0} J^*_{tot} = 0, \tag{16}$$

$$\lim_{w_{absorption} \to \infty} J^*_{tot} = \frac{w_{c,b}\, e^{-\frac{\Delta G^\circ_{a,b} + \Delta G^\circ_{b,c}}{k_B T}} \sqrt{\frac{w_{b,a}}{w_{c,b}}}}{2e^{-\frac{\Delta G^\circ_{a,b} + \Delta G^\circ_{b,c}}{2k_B T}} + \sqrt{\frac{w_{b,a}}{w_{c,b}}}}. \tag{17}$$

Indeed, as $w_{\text{absorption}} \to 0$ in Eq. (16), the Markov chain equilibrates, satisfying detailed balance and forbidding product turnover. Analytical behavior at intermediate values of $w_{\text{absorption}}$ is plotted in Figure S2B.

In general, chemical reactions subject to the Sabatier tradeoff do not maximize $J_{\text{tot}}$ and are therefore rate-limited by binding or unbinding. To demonstrate this, we sample over a wide range of parameter space and calculate $(w_{a,b}, w_{b,c})$ (Fig. S2C). In Section 3 we show that in certain limits, satisfying $w_{a,b} = w_{b,c}$ corresponds to achieving the maximum rate $J^*_{\text{tot}}$. In general, points in Figure S2C do not fall on the $w_{a,b} = w_{b,c}$ line labeled ‘rate maximized’, indicating that binding or unbinding is rate limiting to the reaction.

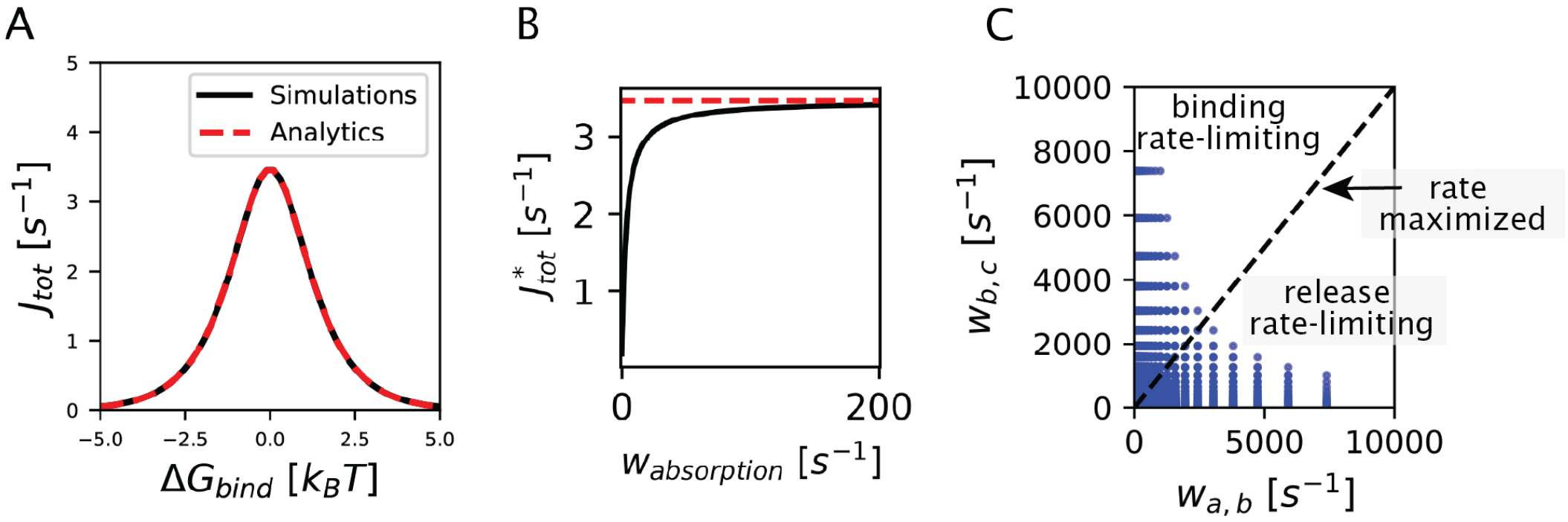

**Fig. S2. Verification that the volcano maximum, $J^*_{tot}$, balances rate-limiting steps of binding or unbinding.** **(A)** Using $J_{\text{tot}} = w_{absorption}\pi_c$ with the analytical results of Eq. (12) is equivalent to solving main text Equation 7 for the 3 state model. Red dashed lines are the analytical results, and black lines are the calculated solution using main text Equation 7. $\Delta G^\circ_{a,b} = \Delta G^\circ_{b,c} = -2\ k_BT$, $w_{b,a} = w_{c,b} = 1\ s^{-1}$, and $w_{absorption} = 2 \cdot 10^5\ s^{-1}$. **(B)** Dependence of the volcano peak, $J^*_{tot}$, on $w_{absorption}$. Analytical behavior at $w_{\text{absorption}} \to \infty$ is plotted in dashed red line. $\Delta G^\circ_{a,b} = \Delta G^\circ_{b,c} = -2\ k_BT$, and $w_{b,a} = w_{c,b} = 1\ s^{-1}$. **(C)** Sampling of 100000 points showing that, in general, binding or release will always be rate-limiting to a reaction. Dashed black line labeled ‘rate-maximized’ indicates where $w_{b,c} = w_{a,b}$, which maximizes $J_{\text{tot}}$ under certain limits (see Section 3 for more detail). $\Delta G_{\text{bind}}$ sampled from $[-1, 1]\ k_BT$, $\Delta G^\circ_{a,b}$ sampled from $[-1, 1]\ k_BT$, $\Delta G^\circ_{b,c}$ sampled from $[-1, 1]\ k_BT$ (ten evenly spaced values each), $w_{b,a}$ sampled from $[10^{-3}, 10^3]\ s^{-1}$, $w_{c,b}$ sampled from $[10^{-3}, 10^3]\ s^{-1}$.

## 3. The six-state model in mathematical detail

**A. Conformational changes in the six-state model.** As mentioned in the main text, we allow a static enzyme subject to the Sabatier tradeoff to adopt different conformations. Biochemically, this could occur by rearranging protein subunits in response to hydrolysis of an ATP molecule (14) or an allosteric effector (15). These rearrangements could give rise to active site geometries that may adjust intermolecular bonding distances (16), metal coordination (17, 18), catalyst-intermediate binding modes (19), or even electric field strength (20). For a catalyst governed by the Sabatier tradeoff, the effect of these molecular-level phenomena is to adjust $\Delta G_{bind}$, by an effective perturbation $\epsilon$. If conformations are chosen appropriately so that conformational binding energies lie to the left and right of the turnover-maximizing $\Delta G^*_{bind}$ in main text Figure 2C, then the ‘fast-fast’ paths become available to the catalyst, as others have observed (21).

We assume that conformational transitions are concomitant with an irreversible energy transduction event, e.g. ATP investment in phosphorylation. ATP hydrolysis performs work on the enzyme, allowing for net movement of protein subunits. There are two ways this irreversible investment may be interpreted; one could assume that the catalyst state $a$ simply binds and uses the energy of hydrolysis to change shape,

$$a_I \underset{\text{ATP}}{\rightarrow} a_{II} \underset{\text{ATP}}{\rightarrow} a_I. \tag{18}$$

Alternatively, the catalyst may be phosphorylated and change shape via a “ping-pong” reaction mechanism (22),

$$a_I \underset{\text{ATP}}{\rightarrow} a_{II}{-}\text{P} \underset{\text{dephosphorylation}}{\rightarrow} a_{II} + \text{P}_i \underset{\text{ATP}}{\rightarrow} a_I{-}\text{P} \underset{\text{dephosphorylation}}{\rightarrow} a_I + \text{P}_i, \tag{19}$$

where $\text{P}_i$ is inorganic phosphate and $x{-}\text{P}$ is a phosphorylated intermediate state. Both of the schemes in Eq. (18) and Eq. (19) are consistent with conformational transitions in main text Fig. 3A.

**B. Solving the six-state model.** Herein, we denote vertex $x_j$ as the catalytic state $x$ in layer $j$. For example, state $a_I$ refers to the free enzyme and substrate chemical state in layer $I$. One may write the form of $\mathbf{L}$ in main text Equation 7 (Eq. (20) and Eq. (21)),

$$\bar{\pi} = \left( \begin{array}{cccccc} \pi_{a_I} & \pi_{b_I} & \pi_{c_I} & \pi_{a_{II}} & \pi_{b_{II}} & \pi_{c_{II}} \end{array} \right)^T, \sum_i \sum_j \pi_{i_j} = 1. \tag{20}$$

$$\mathbf{L} = \begin{bmatrix}
-w_{a_I,b_I} - w_{I,II} & w_{b_I,a_I} & w_{\text{absorption}} & w_{II,I} & 0 & 0 \\
w_{a_I,b_I} & -w_{I,II} - w_{b_I,a_I} - w_{b_I,c_I} & w_{c_I,b_I} & 0 & w_{II,I} & 0 \\
0 & w_{b_I,c_I} & -w_{I,II} - w_{c_I,b_I} - w_{\text{absorption}} & 0 & 0 & w_{II,I} \\
w_{I,II} & 0 & 0 & -w_{II,I} - w_{a_{II},b_{II}} & w_{b_{II},a_{II}} & w_{\text{absorption}} \\
0 & w_{I,II} & 0 & w_{a_{II},b_{II}} & -w_{b_{II},a_{II}} - w_{II,I} - w_{b_{II},c_{II}} & w_{c_{II},b_{II}} \\
0 & 0 & w_{I,II} & 0 & w_{b_{II},c_{II}} & -w_{c_{II},b_{II}} - w_{II,I} - w_{\text{absorption}}
\end{bmatrix} \tag{21}$$

Now, we (i) substitute main text Equations 3, 4, into Eq. (21), (ii) enforce that $\Delta G_{bind,I} = \Delta G^*_{bind} + \epsilon$, $\Delta G_{bind,II} = \Delta G^*_{bind} - \epsilon$, and (iii) substitute Eq. (14) for $\Delta G^*_{bind}$, yielding a matrix expression for $\mathbf{L}$. As mentioned in the paper, one may solve main text Equation 7 to calculate the steady-state occupancies of the network. Alternatively, one could also implement the matrix tree theorem, detailed in Section 5.

## C. Six-state model analytics.

***C.1. Symmetric switching.*** In this section, we provide analytical guarantees that conformational switching, achieved by a dynamic catalyst, can produce a speedup beyond the static speed limit in a highly simplified model. Here, we will consider an enzyme with two complementary conformations. In conformation $I$, capture is fast and completion is slow. In conformation $II$, capture is slow and completion is fast. Importantly, in this simplified model, we will neglect backward reactions. This results in the following four-state scheme:

$$a_I \xrightarrow[f]{\text{fast}} b_I \xrightarrow[s]{\text{slow}} a_I, \qquad a_{II} \xrightarrow[s]{\text{slow}} b_{II} \xrightarrow[f]{\text{fast}} a_{II}, \tag{22}$$

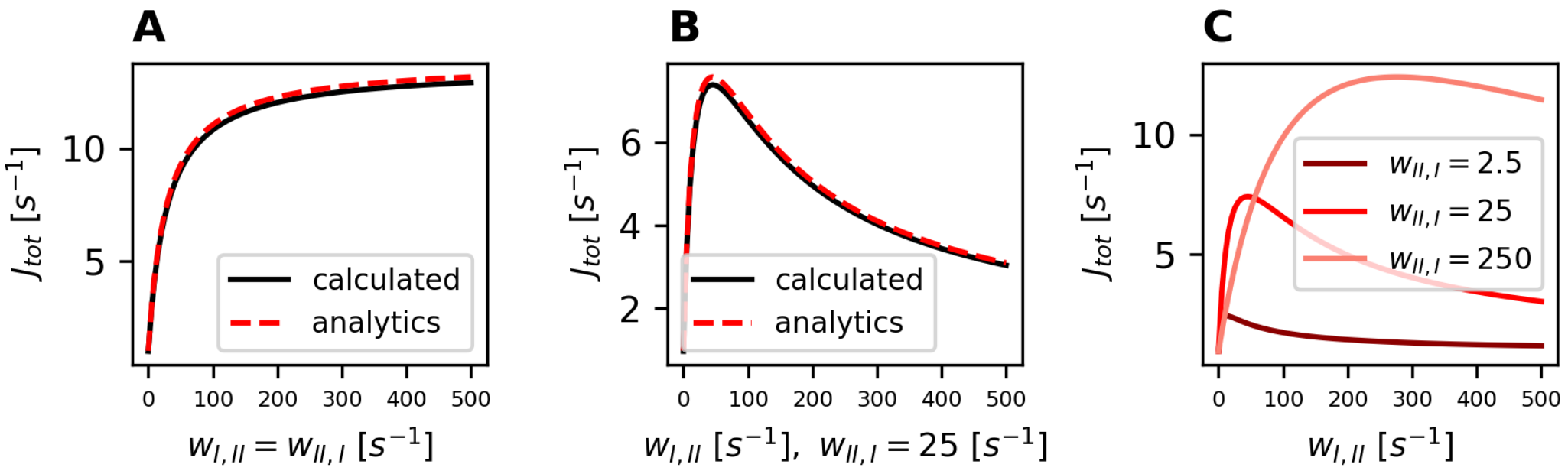

**Fig. S3. Observation of catalytic resonance for the six-state model.** **(A)** For symmetric switching, $J_{\text{tot}}$ increases monotonically with increasing transition rates. **(B)** For asymmetric switching, there is an optimal rate of switching where turnover is maximized (catalytic resonance). **(C)** Observations of catalytic resonance are robust to the fixed transition rate $w_{II,I}$. $w_{II,I} = 25\ s^{-1}$ curve is the same as the black curve in (B). In all sub-panels, $\Delta G^{\circ}_{a,b} = \Delta G^{\circ}_{b,c} = -2\ k_BT$, $w_{\text{absorption}} = 2 \cdot 10^5\ s^{-1}$, $w_{b,a} = w_{c,b} = 1\ s^{-1}$, and $\epsilon = 2\ k_BT$.

where the transitions $b_i \rightarrow a_i$ turn over product (we neglect the product state for simplicity). Consistent with the full six-state model, we parameterize the fast and slow rate constants as

$$f = ke^{\Delta\varepsilon}, \qquad s = ke^{-\Delta\varepsilon}, \qquad fs = k^2, \tag{23}$$

where $k$ is a rate constant in units of $s^{-1}$ and $\Delta\varepsilon = \epsilon/k_BT$. Consider first either conformation on its own. This gives a static two-step enzyme with turnover

$$J_{\text{static}} = \frac{fs}{f+s} = \frac{k^2}{f+s}. \tag{24}$$

Since $f + s \geq 2k$, we immediately find

$$J_{static} \leq \frac{k}{2}, \tag{25}$$

where the equality holds only when $f = s = k$. Thus, a static enzyme is fastest when its two chemical steps are balanced. Any separation between a fast and a slow step decreases its turnover. We first consider symmetric switching between the two conformations:

$$a_I \underset{w}{\overset{w}{\rightleftharpoons}} a_{II}, \qquad b_I \underset{w}{\overset{w}{\rightleftharpoons}} b_{II}. \tag{26}$$

The symmetry of the model implies

$$p_{a_I} = p_{b_{II}} = x, \qquad p_{b_I} = p_{a_{II}} = y. \tag{27}$$

Stationarity and normalization then give

$$(f+w)x = (s+w)y, \qquad x + y = \frac{1}{2}. \tag{28}$$

Solving these equations, we find

$$x = \frac{s+w}{2(f+s+2w)}, \qquad y = \frac{f+w}{2(f+s+2w)}. \tag{29}$$

Product forms from $b_I$ at rate $s$ and from $b_{II}$ at rate $f$. The dynamic turnover is therefore

$$J_{\text{dyn}} = sp_{b_I} + fp_{b_{II}} = \frac{2k^2 + w(f+s)}{2(f+s+2w)}. \tag{30}$$

To compare this with the bound $k/2$, we subtract:

$$J_{\text{dyn}} - \frac{k}{2} = \frac{(w-k)(f+s-2k)}{2(f+s+2w)}. \tag{31}$$

Because $fs = k^2$, the arithmetic–geometric mean inequality gives $f + s \geq 2k$, with strict inequality whenever the two conformations are distinct. The sign of the speed gain is therefore controlled entirely by $w - k$. Thus,

$$w > k \tag{32}$$

is precisely the condition for dynamic turnover to exceed $k/2$. This analytically reproduces previous work implying that dynamic catalysts need only switch fast enough compared to the reaction timescale for maximum turnover rates (21).

In particular,

$$w > k \qquad \Longrightarrow \qquad J_{\text{dyn}} > \frac{k}{2} > J_{\text{static}}. \tag{33}$$

This result has a simple interpretation which we have already discussed several times. A static enzyme must use the same conformation for both steps and must therefore compromise between fast capture and fast completion. A switching enzyme can use the fast capture step from conformation $I$ and the fast completion step from conformation $II$. This analytic result in a simple limit gives us a rough quantitative estimate of when dynamic catalysis can overcome the static speed limit: when the switching rate is faster than the geometric-mean kinetic rate $k$.

For symmetric switching, note that speed increases monotonically with switching rate $w$:

$$\frac{dJ_{\text{dyn}}}{dw} = \frac{(f-s)^2}{2(f+s+2w)^2} \geq 0. \tag{34}$$

In the limit of rapid switching,

$$J_{\text{dyn}}^{\text{max}} = \frac{f+s}{4} = \frac{k}{2}\cosh\Delta\varepsilon. \tag{35}$$

This is the upper bound of a dynamic catalyst for fixed conformations $I$ and $II$.

As shown in Figure S3A, when Eq. (30) is compared to the solution of main text Equation 7, the analytical solution overestimates $J_{\text{tot}}$ because we assumed that reaction rates are irreversible.

### *C.2. Asymmetric switching.*

We can also model independent modulation of conformational transition rates in our simplified setting to show the phenomenon of catalytic resonance. We will do so by fixing one of the switching rates while varying the other. Let

$$w_+ = w_{I \to II}, \qquad w_- = w_{II \to I}. \tag{36}$$

We can solve the four-state steady state and find that

$$J_{\text{dyn}}(w_+, w_-) = \frac{fs}{f+s} + \frac{(f-s)^2 w_+ w_-}{(f+s)(w_+ + w_-)(f+s+w_+ + w_-)}. \tag{37}$$

The first term is the static turnover of either conformation. The second is the gain from cycling between complementary conformations. This gain vanishes if either switching direction is absent, i.e., if switching is irreversible.

At fixed $w_-$, differentiating with respect to $w_+$ gives

$$\frac{\partial J_{\text{dyn}}}{\partial w_+} = \frac{(f-s)^2 w_- \left[w_-(f+s+w_-) - w_+^2\right]}{(f+s)(w_+ + w_-)^2(f+s+w_+ + w_-)^2}. \tag{38}$$

The turnover is therefore maximal at

$$w_+^* = \sqrt{w_-(f+s+w_-)}. \tag{39}$$

This is a simple analytical form of catalytic resonance. When $w_+$ is too small, the enzyme does not reach the fast-completion conformation often enough. When $w_+$ is too large compared with the return rate $w_-$, the enzyme spends most of its time in conformation $II$, where capture is slow. Maximum turnover occurs when the two switching directions are matched to the chemical timescales (Fig. S3B, S3C).

## D. Six-state model limits.

Here, we provide limiting behavior showing agreement between the three state model and the six-state model (Fig. S4).

As stated in the main text, as the conformations become identically competent at binding and unbinding, there is no improvement in the reaction turnover over steady-state, and the 6-state model recovers the 3-state model when plotted as a function of $\Delta G_{bind}$ (Fig. S4A).

We additionally validated our implementation of the matrix tree theorem (Section 5) when applied to the six-state model. Indeed, as shown in Figure S4B, there is no distinction between solving main text Equation 7 and the matrix tree theorem.

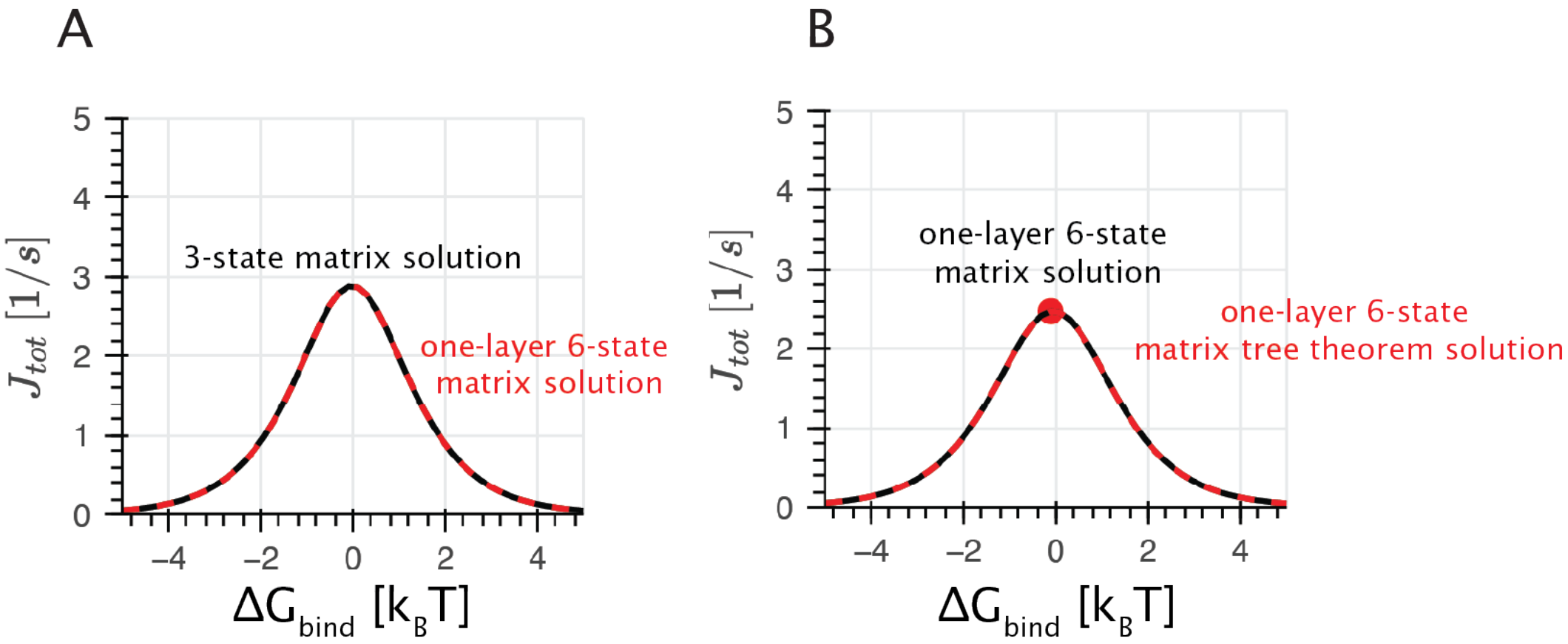

**Fig. S4. The six-state model recovers the three-state model in certain limits. (A)** In the ‘one-layer’ limit where $w_{I,II}, w_{II,I} \to \infty$, $\epsilon = 0$, the behavior of the three-state model and the six-state model align because the conformations can no longer access the ‘fast-fast’ behavior afforded in main text Figure 3C. **(B)** The matrix tree theorem recovers the same behavior as solving main text Equation 7 (annotated as ‘matrix solution’). In all simulations, $\Delta G^{\circ}_{a,b} = \Delta G^{\circ}_{b,c} = -1\ k_BT$, $w_{absorption} = 2 \cdot 10^5\ s^{-1}$, $w_{b,a} = w_{c,b} = 1\ s^{-1}$.

## 4. The eight-state model

In this section, we develop an analogous implementation of the Sabatier tradeoff in the main text, but with the assumption that there is an intermediate, substrate to product reaction step that is rate limiting. For a free catalyst site $*$, one may write a four-state reaction scheme,

$$\underset{\text{state a}}{* + \text{S}} \rightleftharpoons \underset{\text{state b}}{\text{S}*} \rightleftharpoons \underset{\text{state c}}{\text{P}*} \rightleftharpoons \underset{\text{state d}}{* + \text{P}}. \tag*{[40]}$$

Like the three-state model, there is an equivalent Markov parametrization of this process as a four-state model (Fig. S5B). Consistent with the Sabatier tradeoff, we assign weights to the binding, reaction and release rates in Eq. (41)-Eq. (43).

$$w_{a,b} = w_{b,a} \exp(-\frac{\Delta G^{\circ}_{a,b} - \Delta G_{\text{bind}}}{k_BT}) \tag*{[41]}$$

$$w_{b,c} = w_{c,b} \exp(-\frac{\Delta G^{\circ}_{b,c}}{k_BT}) \tag*{[42]}$$

$$w_{c,d} = w_{d,c} \exp(-\frac{\Delta G^{\circ}_{c,d} + \Delta G_{\text{bind}}}{k_BT}) \tag*{[43]}$$

The chemical reaction coordinate corresponding to Eq. (41)-Eq. (43) is diagrammed in Figure S5A. The parameter $\Delta G^{\circ}_{b,c}$ may be interpreted as an effective activation energy under the Bell-Evans-Polanyi assumption, but is equivalently modeled as a thermodynamic energy difference between catalyst-bound substrate and catalyst-bound product states. Ultimately, the four-state model differs from its cognate three-state model in that the intermediate reaction step may become rate-limiting, but recovers an attenuated volcano plot indicative of the Sabatier tradeoff compared to the three-state model (Fig. S5C, top row).

One may now ask how the four-state model behaves when subjected to dynamic catalysis (Fig. S5C, bottom row). Indeed, just as with the three-state model, an eight-state model with two layers can be constructed from the four-state model with layers $I$ and $II$. Heatmaps that recover dynamic catalytic behavior may be achieved by defining catalyst conformational transition parameters $(\epsilon, w_{I,II}, w_{II,I})$. In the limit of slow catalyst-bound reaction ($w_{b,c} \to 0$), the Sabatier tradeoff is no longer rate-limiting, leading to an attenuation of the volcano plots in Figure S5C. Accordingly, the benefits of dynamic operation on turnover are also impeded; there is less benefit to dynamic operation with slower $b \to c$ reaction rates (Figure S5C, bottom row).

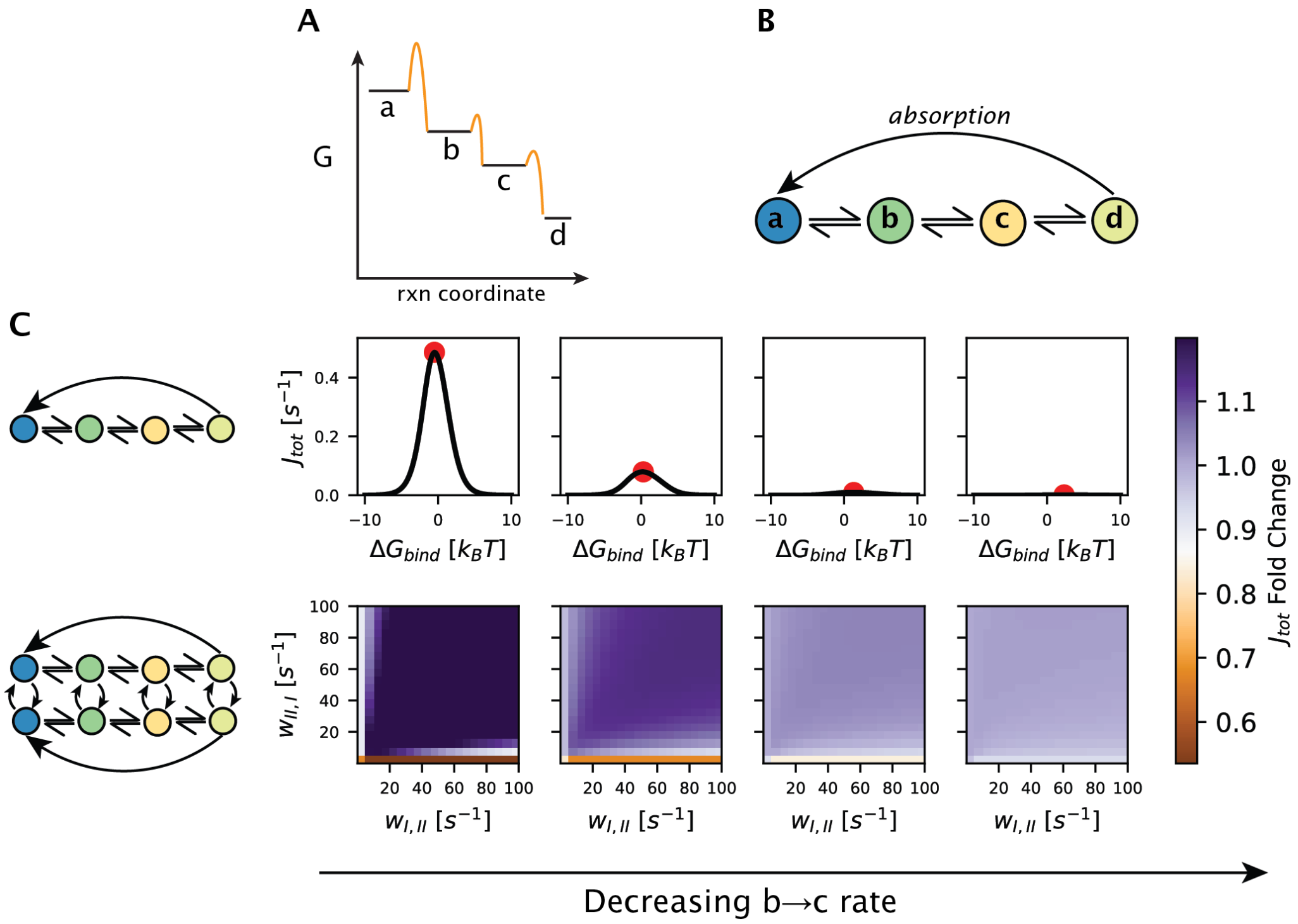

**Fig. S5. A rate-limiting product conversion step attenuates the Sabatier tradeoff.** **(A)** shows the reaction coordinate diagram for the four-state model. By contrast to the three-state model, there are two catalyst-bound intermediates ($\mathrm{b}$ and $\mathrm{c}$) and the rate of $\mathrm{b} \rightarrow \mathrm{c}$ is the rate of catalyst-mediated product formation. **(B)** shows the 1-layer parametrization of the four-state model. **(C)** For decreasing rate of $\mathrm{b} \rightarrow \mathrm{c}$ formation ($w_{c,b} = 10^0, 10^{-1}, 10^{-2}, 10^{-3}\ s^{-1}$ from left to right), the diagnostic volcano plot and the corresponding dynamic rate increases are attenuated. Heatmaps (bottom row) are normalized to the corresponding $J^*_{tot}$ of their cognate volcano plots (annotated red points on the top row). In all plots, $\Delta G^\circ_{a,b} = -2\ k_BT$, $\Delta G^\circ_{b,c} = 0\ k_BT$, $\Delta G^\circ_{c,d} = -2k_BT$, and $w_{b,a} = w_{d,c} = 1\ s^{-1}$. For the heatmaps, $\epsilon = 2\ k_BT$ is defined, as in the main text, as the offset of catalyst conformations from the volcano maximum during dynamic operation.

## 5. The matrix tree theorem

The matrix tree theorem establishes steady-state Markov chain occupancies in the language of their constituent spanning trees (23, 24). Spanning trees are subchains of the Markov chain where (i) all vertices in the Markov chain are involved in the subchain and (ii) the addition of one more edge in the Markov chain would create a cycle and violate the tree definition (Fig. S6) (25, 26). Additionally, a directed spanning tree can be rooted at a vertex $i$, in which the edges of the tree are directed towards $i$. The matrix tree theorem states,

$$\pi_i = \frac{\sum_{t \in \text{trees rooted at } i} \left( \prod_{i\text{-directed edge j} \in t} w_j \right)}{\sum_i \left( \sum_{t \in \text{trees rooted at } i} \prod_{i\text{-directed edge j} \in t} w_j \right)} \tag{44}$$

Intuitively, the numerator of Eq. (44) states that the state probabilities may be obtained by summing over its probability influxes. The denominator of Eq. (44) is the normalization constant which enforces that $\sum_i \pi_i = 1$. Solving Eq. (44) is equivalent to solving Eq. 7 in the main text (Fig. S4B). In fact, the denominator may be calculated directly from the matrix $\mathbf{L}$ in main text Equation 7 (27),

$$\sum_i \left( \sum_{t \in \text{trees rooted at } i} \prod_{i\text{-directed edge j} \in t} w_j \right) = \sum_i \det \left( -\mathbf{L}^{(i)} \right). \tag{45}$$

Here $\mathbf{L}^{(i)}$ is $\mathbf{L}$ with row $i$ and column $i$ removed; $\det(\mathbf{L})$ itself is zero, because the columns of $\mathbf{L}$ sum to zero.

An equivalent version of the matrix tree theorem exists for cycle fluxes instead of vertex probabilities. The intuition behind the cyclic version is similar, though the proof proceeds differently (25, 28). At steady-state, one can consider a graphical transformation where the cycle under consideration is contracted into a single vertex $i'$. Then, one applies a modified matrix tree theorem,

$$J_\kappa = \frac{\left(\Pi_{\text{edge } j \in \kappa} w_j\right)\left(\sum_{t \in \text{tree with root } i'} \left(\prod_{i'\text{-directed edge j} \in t} w_j\right)\right)}{\sum_i \left(\sum_{t \in \text{trees rooted at } i} (\prod_{i\text{-directed edge j} \in t} w_j\right)} \tag{46}$$

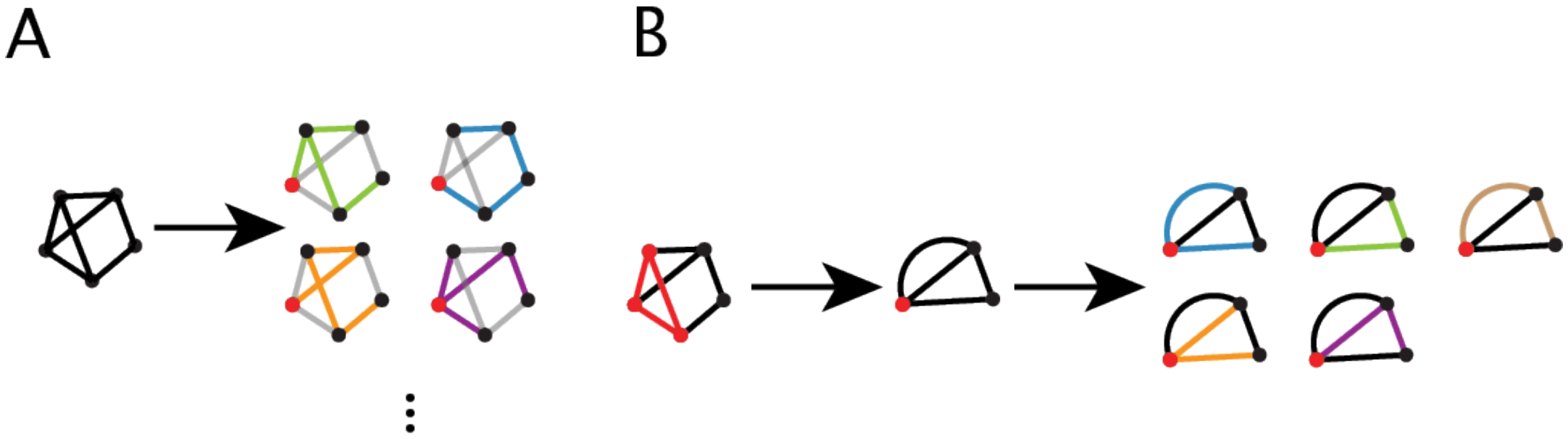

**Fig. S6. The Matrix Tree Theorem decomposes Markov chain occupancies and fluxes into constituent spanning trees.** **(A)** Markov graphs can be decomposed into their constituent spanning trees. 4 example constituent spanning trees are rooted at the vertex in red. **(B)** The matrix tree theorem can calculate cycle fluxes. For the given red cycle $\kappa$, one can transform the graph into one where cycle vertices are contracted to a single vertex. Then, one applies the regular Matrix Tree Theorem. The resultant product, up to a $\kappa$-dependent constant, are the cycle fluxes.

The first term in Eq. (46)'s numerator gives the probability fluxes within $\kappa$, while the second term gives the fluxes into $\kappa$. By enumerating the different cycles in the Markov chain and applying Eq. (46) iteratively, one can decompose the total flux in the Markov chain into fluxes in its constituent cycles.

The flux through any transition is the sum of Eq. (46) over every simple cycle that contains it. The six-state network has 21 simple cycles. Eight of them pass through an absorption transition and therefore carry all of the turnover; we classify these eight, together with the three round trips between conformations that we call futile cycles (Fig. S7). The ten-state network has 73 simple cycles, 24 of which pass through the absorption transitions of each product. Fig. S8 shows the eight per product that we sum, together with the five round trips between conformations. Over the parameter ranges sampled in this work these eight carry at least 98% of the right-product flux and 95% of the wrong-product flux, so the selectivities computed from them lie up to 3% above the ratio of the exact steady-state product fluxes, $w_{\text{absorption}}\pi_c$.

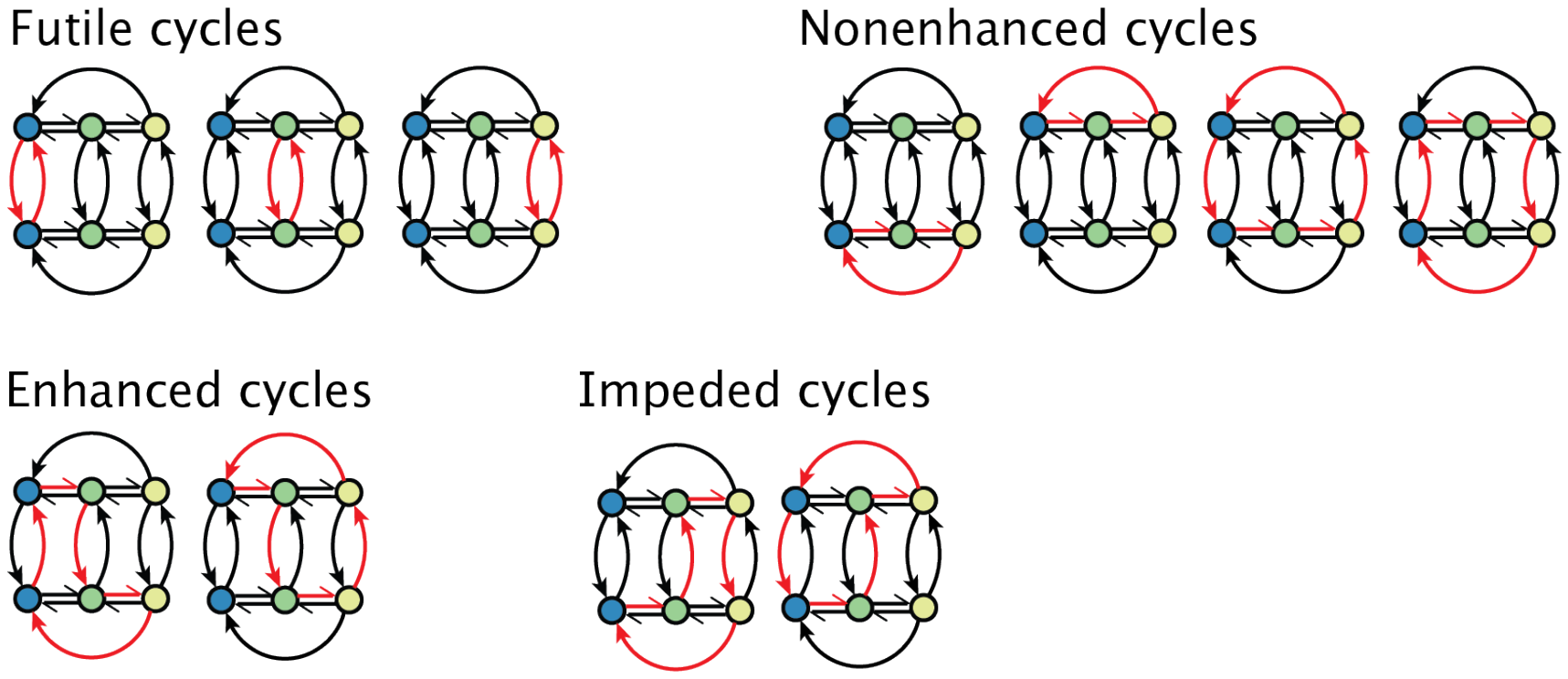

**Fig. S7. Cycles for the six-state model.** The 11 cycles used to calculate chemical flows in the six-state model: the eight cycles through an absorption transition and the three round trips between conformations. The network shown is the same as main text Figure 3B.

## 6. Dynamic catalytic phase space

In this section, we detail the dependencies of the six-state model on the reaction parameters $\Delta G^\circ_{a,b}, \Delta G^\circ_{b,c}$. Though the frontiers of the phase space are preserved, their shapes change markedly depending on the exergonicity of the overall reaction, $\Delta G^{\circ}_{\text{reaction}}$. We reproduce main text Figure 4C, where the $\Delta G^{\circ}_{\text{reaction}} = -4\ k_BT$ alongside cognate phase spaces where $\Delta G^{\circ}_{\text{reaction}} = 0\ k_BT, +4\ k_BT$ (Fig. S9).

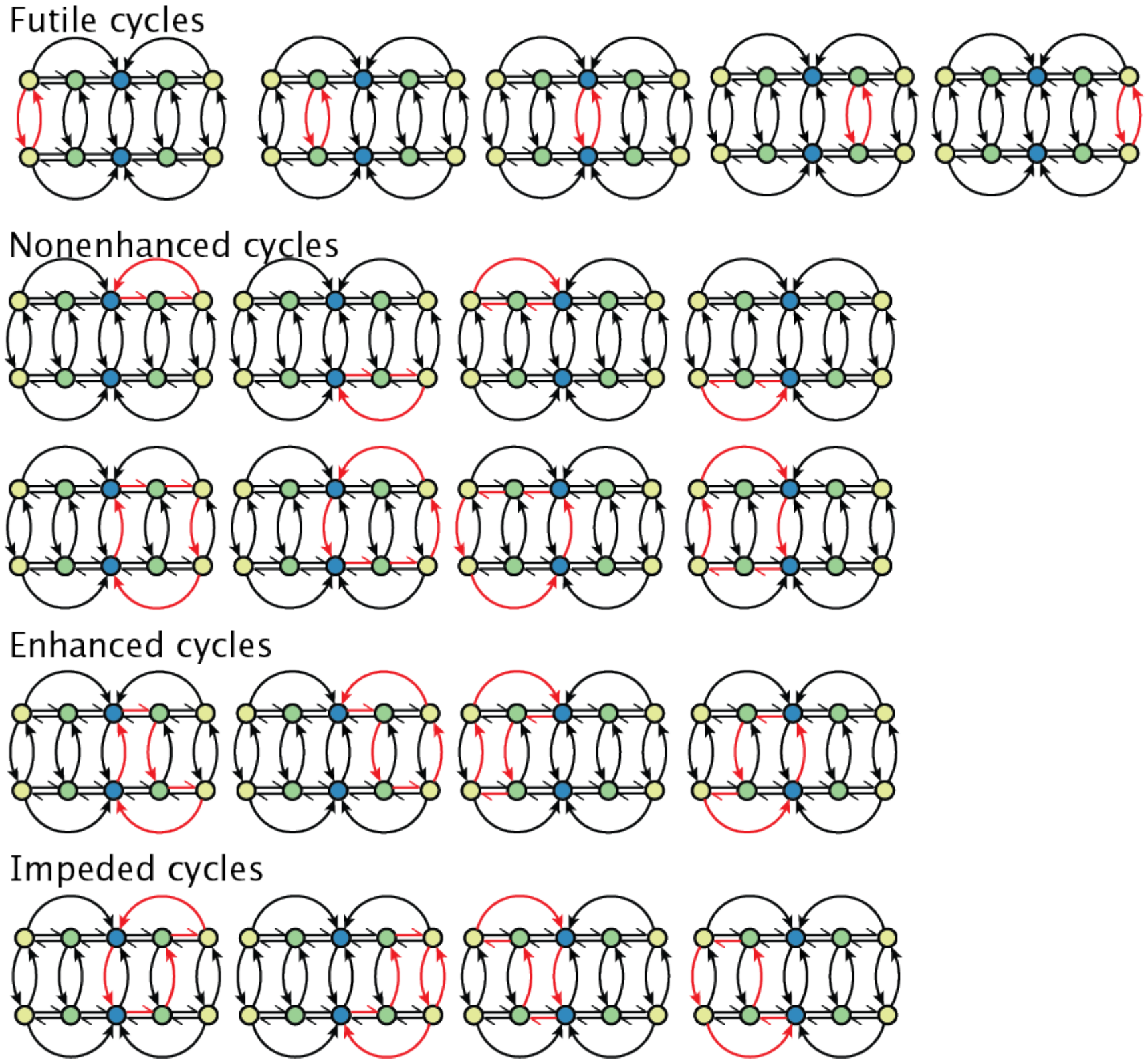

**Fig. S8. Cycles for the 10-state model.** The 21 cycles used to calculate chemical flows in the 10 state model: eight of the 24 cycles through the absorption transitions of each product, and the five round trips between conformations. The network shown is the same as main text Figure 5A. Cycles are indicated in red. If a cycle results in turnover along the irreversible absorption arrow, it is overall irreversible, so cognate reverse arrows are not highlighted in red.

Overall, the qualitative shape of the frontiers, annotated in main text Figure 4C, remains the same. However, as the reaction becomes more unfavorable, one observes that (i) frontier 1 saturates at a maximum value of $\bar{v}$, (ii) the maximum value of $\bar{v}$ increases, and (iii) the amount of futile cycling allowed in the model increases. These results indicate that the frontier curves introduced in this work are effective at constraining the behavior of many types of chemical reactions. Frontier 2 and the largest $\bar{q}$ in each panel are set by the upper limit of the sampled switching rates ($10^3\ s^{-1}$): at fixed $\epsilon$, $\bar{v}$ rises with the switching rate and saturates.

In the remainder of this section, we focus on frontier 1 in main text Figure 4C, where increasing futile cycling $\bar{q}$ increases $\bar{v}$, but with diminishing returns. That is,

$$\text{Given } \bar{q}_1 < \bar{q}_2, \qquad \left.\frac{d\bar{v}}{d\bar{q}}\right|_{\bar{q}=\bar{q}_1} > \left.\frac{d\bar{v}}{d\bar{q}}\right|_{\bar{q}=\bar{q}_2}. \tag{47}$$

Eq. (47) states that as futile cycling rises from, say, $\bar{q} = 0 \rightarrow 1$, there are massive gains in speed, but as $\bar{q} = 1 \rightarrow 2$, for example, there is less of a turnover benefit.

We sought to reframe frontier 1 as a Pareto frontier where choices to increase turnover must necessarily sacrifice energy to do so (29). We defined an energy efficiency $\Xi$,

$$\Xi = 1 - \frac{J_{\text{futile}}}{J_{\text{tot}} + J_{\text{futile}}}. \tag{48}$$

Eq. (48) asks what proportion of the total cycle turnover in the network is allocated towards futile cycling versus turnover cycling. Increasing futile cycling detracts from energy efficiency. Performing searches along the $(\bar{v}, \Xi)$ phase space reveals a Pareto frontier, where choices along the frontier boundary traverse a “faster speed, less energy efficient” tradeoff (Fig. S10). Our findings indicate that dynamic catalysts, despite evading the allocation constraints described in Section 1, still must allocate chemical flux between futile cycles and turnover cycles.

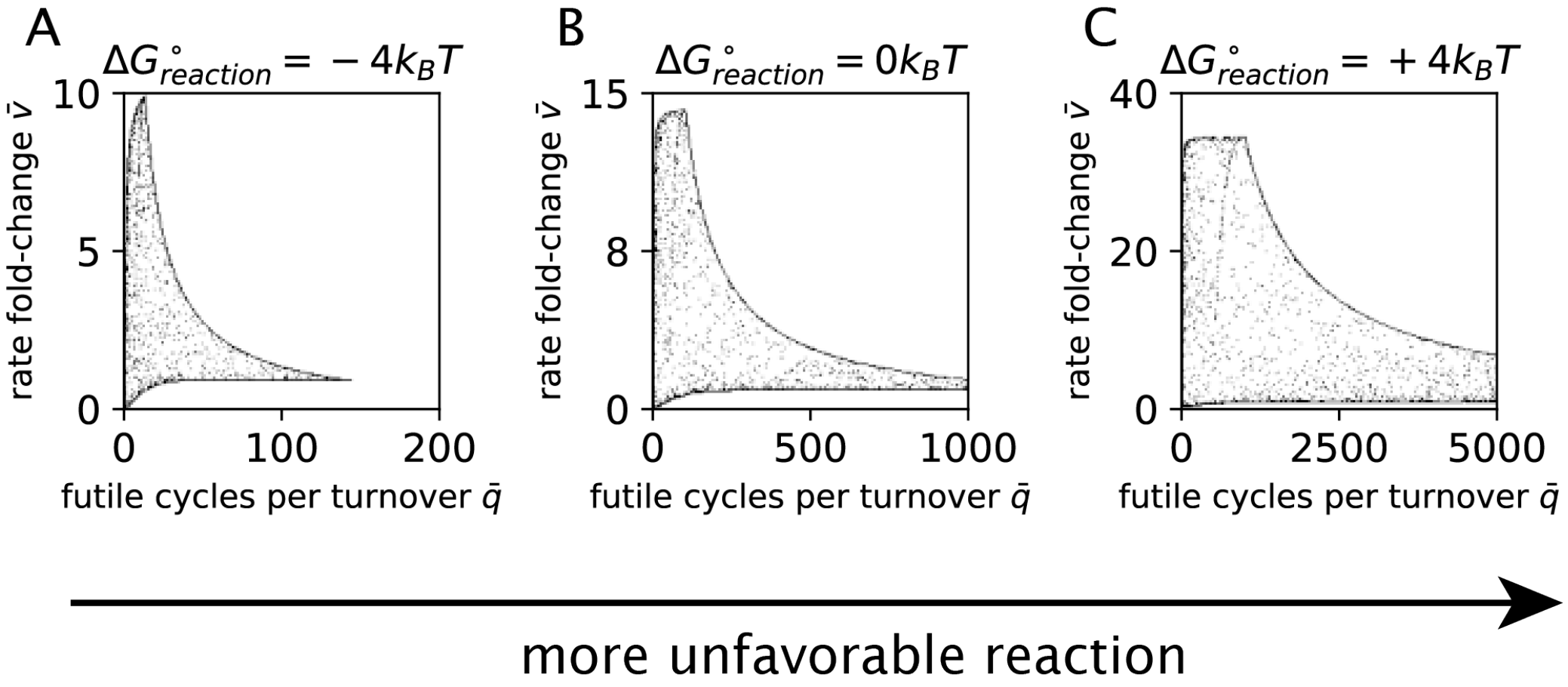

**Fig. S9. Phase space frontiers are unperturbed by reaction favorability.** Six-state phase spaces where **(A)** $\Delta G^{\circ}_{\text{reaction}} = -4k_BT$, **(B)** $\Delta G^{\circ}_{\text{reaction}} = 0k_BT$, and **(C)** $\Delta G^{\circ}_{\text{reaction}} = 4k_BT$. Across a wide range of $\Delta G^{\circ}_{\text{reaction}}$, the overall shape of the phase space does not change, although the frontiers grow or shrink between plots. As in main text Figure 4C, $w_{I,II}$, $w_{II,I}$ were sampled from $[10^{-3}, 10^{3}]\ s^{-1}$, and $\epsilon$ was sampled from $[0, 3]\ k_BT$.

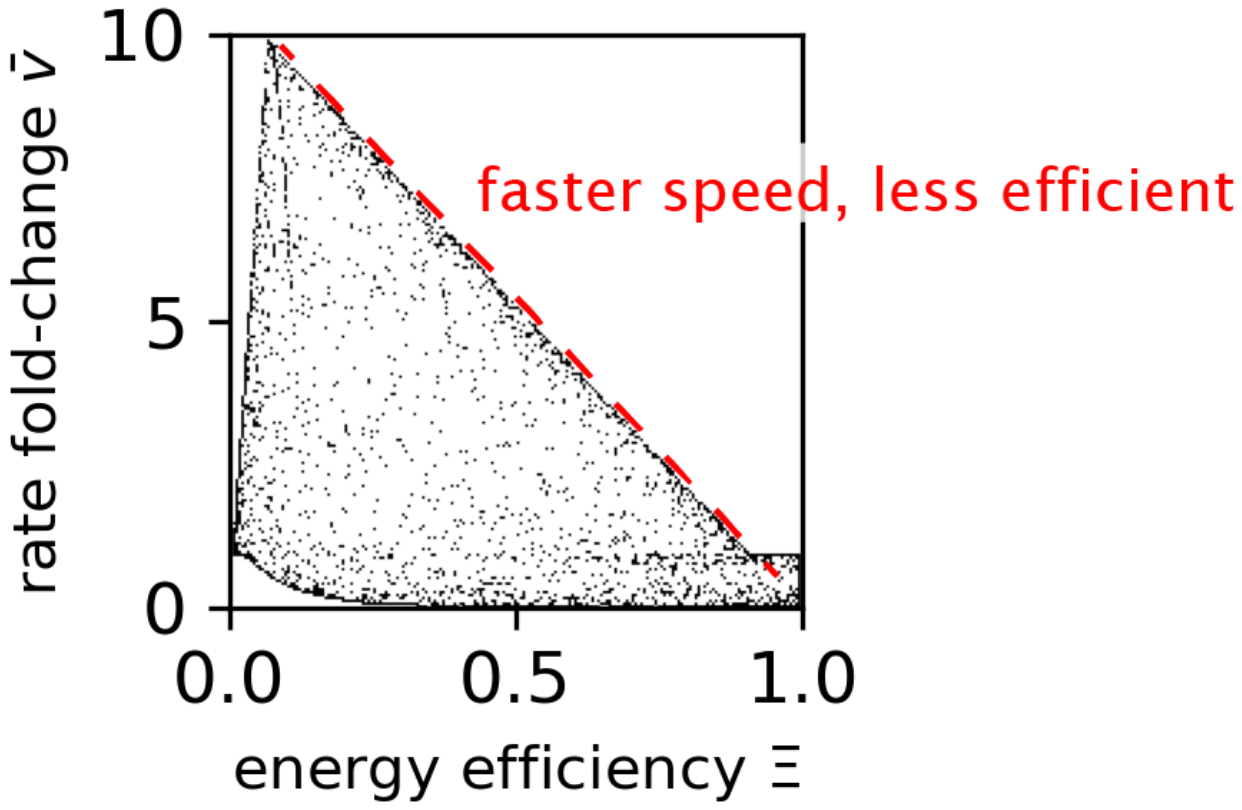

**Fig. S10. Emergent Pareto frontiers of dynamic catalysis.** The six-state model was simulated to find the bounding regions of the speed-efficiency $(\bar{v}, \Xi)$ phase space. The faster speed, less efficient Pareto frontier is annotated in red. As in main text Figure 4C, $w_{I,II}$, $w_{II,I}$ were sampled from $[10^{-3}, 10^{3}]\ s^{-1}$, and $\epsilon$ was sampled from $[0, 3]\ k_BT$.

## 7. The AAA ATPase model

AAA ATPases are a diverse family of enzyme complexes that transduce chemical energy, gained by binding and hydrolyzing ATP, to perform mechanical work. Several members, like the bacterial ClpX protein and the mammalian VCP protein, use ATP's chemical energy to unfold proteins and processively pass them through their central pore (Fig. S11A) (30). Since AAA ATPases often form hexameric assemblies (Fig. S11A) containing 6 ATP-hydrolyzing units, one can calculate the expected ratio of ATP hydrolysis to protein unfolding rates, which is a measure of the amount of mechanical work performed per unit energy input. We'll call this ratio $v_u/v_h$ here.

The processive nature of these unfoldases means that the reaction substrate and product are structurally similar. Indeed, as VCP and ClpX function as protein unfoldases, they extrude their protein substrates in a residue agnostic, “hand-over-hand” mechanism (30, 31). Advancing along the substrate, then, requires that the enzyme bind the peptide backbone and translocate that backbone in order to bind the next stretch of peptide backbone. If backbone contacts are too weak, the enzyme will backslide. If they are too strong, then it will not advance. The basic assumptions of the Sabatier tradeoff are therefore satisfied in these systems, and so it is sensible to ask if and how their coupling to chemical energy (ATP) accelerates their processing of polymeric substrates as quantified by the $v_u/v_h$ ratio.

Quantifying this ratio requires measurements of ATP consumption and unfolding rates, but these measurements are challenging to perform simultaneously (14). Consequently, it is unclear if the ratio $v_u/v_h$ is fixed and determined by the enzyme structure (direct coupling) or variable and in excess of structural expectation (loose coupling). Our model of stochastic dynamic catalysis indicated that futile cycling can improve reaction turnover, which is measured as the rate of protein processing by AAA ATPases like VCP. This arrangement could produce the loose ATP couplings that have been measured.

For example, disease-associated mutations in VCP have been shown to increase substrate processing rates and ATP hydrolysis (35). However, substrate processivity changes nonstoichiometrically with ATP hydrolysis, meaning that the $v_u/v_h$ ratio varies across perturbations. These observations are interpreted as a decoupling of ATP from the mechanochemical cycle. Perturbing VCP with allosteric activators also decouples substrate protein processing from ATP hydrolysis rates (36).

Since these systems couple energy sources to reaction progress and are plausibly subjected to the Sabatier tradeoff, we proceeded to model unfolding coupling regimes under a dynamic catalytic framework. In the same style as main text Figure 3, we allow the coupling of ATP to drive the reaction out of steady-state (Fig. S11B). Two unfoldase conformers ($I$ and $II$) are able to conduct the reaction at either extreme of $\Delta G_{\text{bind}}$. We assume that ATP hydrolysis kinetics are fixed by the unfoldase structure. Hence, the conformational transition rates are identical across all states.

Using this model, we generated single-molecule traces of unfoldase progress for different dynamic configurations (Fig. S11D). One such configuration is the directly coupled ATPase. In this configuration, excess ATP hydrolysis is disallowed: each additional unit of ATP hydrolysis entails stoichiometric increases in substrate processing. In this limit, normalized futile cycling $\bar{q} \to 0$ and processivity is limited (red dot and traces in Figs. S11C and S11D).

By contrast, certain drugs and mutations can completely decouple ATP hydrolysis from substrate processing (35, 36). In this regime, ATP hydrolysis does not contribute directly to substrate turnover. The simulated single-molecule data supports mild turnover benefits in this setting (blue dot and traces in Figs. S11C and S11D). However, the knock-on effects from these perturbations (e.g., excessive ATP hydrolysis) could incur fitness defects as has been suggested by others (37). Our model evinces an intermediately coupled regime where some amount of futile ATP cycling is beneficial for turnover. By relaxing direct coupling requirements, the unfoldase experiences massive gains in processivity, indicated by fast progress along the unfoldase substrate (green dot and traces in Figs. S11C and S11D).

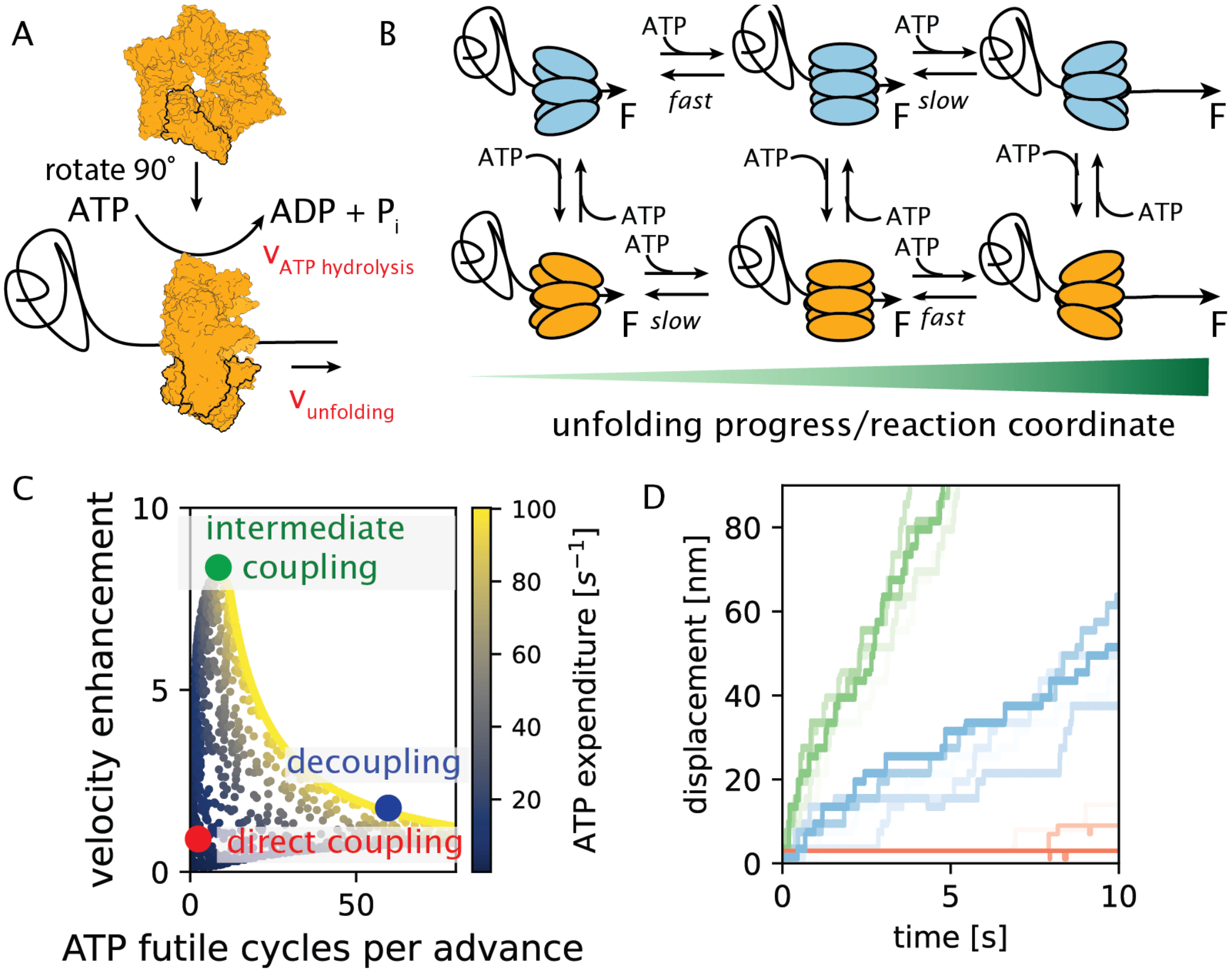

**Fig. S11. Relaxing stringent coupling increases ATPase processivity.** **(A)** shows the cryo-EM structure of the hexameric ATPase ClpX (PDB: 6SFW) barrel (top) and its engagement with its protein substrate (bottom). Concomitant with the investment of ATP, ClpX will unfold and extrude the protein substrate. **(B)** models ClpX progress as a dynamic Markov chain. Protein complex conformation switches between two states. Each state catalyzes complementary steps of the overall reaction cycle, so that ATP hydrolysis may benefit unfoldase velocity. **(C)** displays the same reaction phase space as main text Fig. 4C, recast as unfoldase behavior. The X-axis is the number of futile ATP hydrolysis events per unit substrate, and the Y-axis is the degree of rate enhancement compared to when ATP hydrolysis is absent. **(D)** displays example (n=10 per condition) single-molecule trajectories of unfoldase behavior for different points of **(C)**'s phase space. With intermediate ATP futile cycling (green), higher processivity is observed than in the coupled (red) or uncoupled (blue) ATPase regimes. Simulations were done using Continuous-Time Monte Carlo sampling (32). We adjusted model parameters to agree with measured speeds of motor proteins (33, 34).

## 8. The five-state, selective model

We detail in this section an example of catalytic selectivity subject to the Sabatier tradeoff. Our implementation of catalytic selectivity appeals to enzymes like the ribosome and DNA polymerase that motivated the development of kinetic proofreading (38, 39). There, reactions involving right and wrong substrates form the same bond (e.g. peptide amides for ribosomes), so the overall reaction exergonicity $\Delta G_{\text{reaction}}$ remains the same. However, even though they form the same covalent bond, these enzymes may discriminate between right and wrong substrate by non-covalent interactions with the template substrate (e.g. the mRNA codon). The free energy difference between these substrates, $\Delta\Delta G_{\text{bind}}$, is typically only a few hydrogen bonds (about 5 $k_BT$ each), requiring that the enzyme amplify these differences to enable high-fidelity translation of proteins, for example.

We define a discriminatory free energy $\Delta\Delta G$,

$$\Delta\Delta G = \Delta G_{\text{bind,R}} - \Delta G_{\text{bind,W}}. \tag*{[49]}$$

Here, $\Delta G_{\text{bind,R}}$ is the substrate binding energy of the rightwards trajectory and $\Delta G_{\text{bind,W}}$ is the substrate binding energy of the leftwards trajectory. $\Delta\Delta G$ is constant regardless of the $\Delta G_{\text{bind}}$ magnitude applied to the catalyst and is enforced to be positive; as in main text Equations 3 and 4, a larger $\Delta G_{\text{bind}}$ means tighter binding, so the right substrate binds more tightly. By varying $\Delta G_{\text{bind}}$, rates of binding and unbinding will change, but $\Delta\Delta G$ will remain constant; tighter correct intermediate binding incurs tighter incorrect

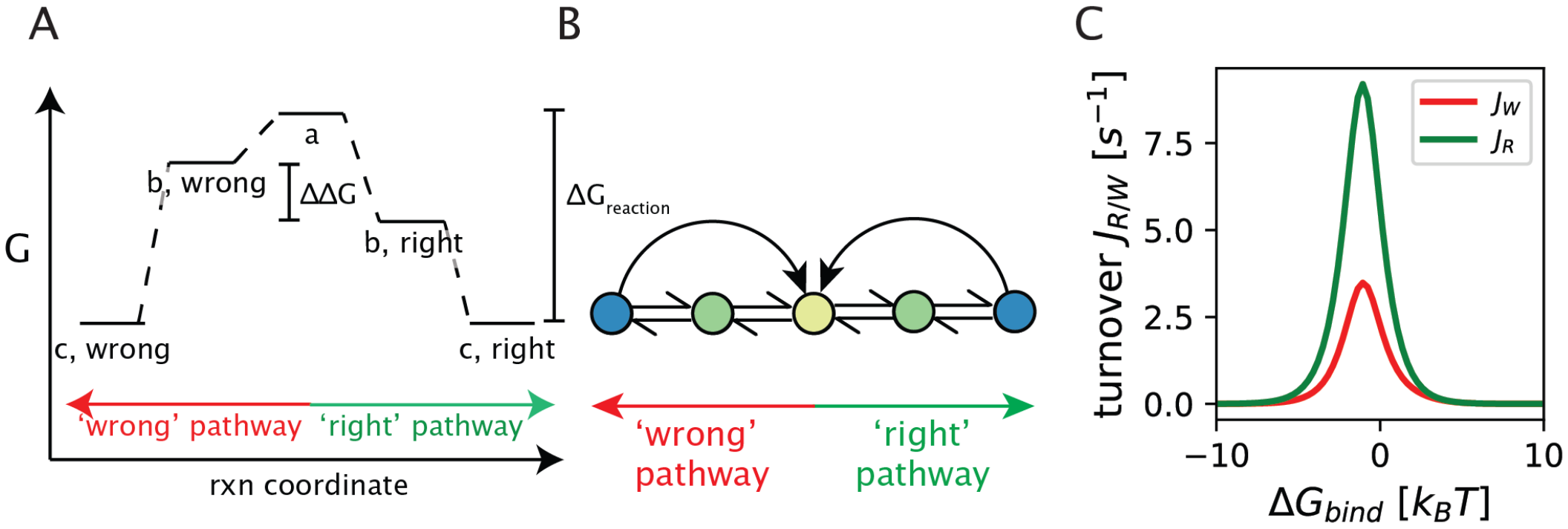

**Fig. S12. The five-state model implements the Sabatier tradeoff.** **(A)** shows a reaction coordinate diagram for the five-state model. Despite the overall reaction favorability $\Delta G^\circ_{\text{reaction}}$ remaining equal between right and wrong substrate incorporation, there is a binding energy difference $\Delta\Delta G$ that distinguishes between correct and incorrect substrate. **(B)** shows the Markov implementation of the five-state model. Like in the reaction coordinate diagram, trajectories may proceed on the right pathway or the leftwards, wrong pathway. **(C)** shows the correct reaction rate $J_R$ or the leftwards reaction rate $J_W$ as a function of $\Delta G_{\text{bind}}$. For both the correct and the incorrect reaction rates, implementing the Sabatier tradeoff recovers diagnostic volcano plots. In these simulations, $\Delta G^\circ_{\text{reaction}} = -6k_BT$ but $\Delta\Delta G = 1k_BT$.

intermediate binding.

For a given $\Delta G_{\text{bind,R}}$, one may similarly write kinetic rate constants as the three-state model (Eq. (50) - Eq. (53)),

$$w_{a,b;R} = w_{b,a;R} \exp(-\frac{\Delta G^\circ_{a,b} - \Delta G_{\text{bind,R}}}{k_BT}) \tag{50}$$

$$w_{b,c;R} = w_{c,b;R} \exp(-\frac{\Delta G^\circ_{b,c} + \Delta G_{\text{bind,R}}}{k_BT}) \tag{51}$$

$$w_{a,b;W} = w_{b,a;W} \exp(-\frac{\Delta G^\circ_{a,b} - \Delta G_{\text{bind,W}}}{k_BT}) = w_{b,a;W} \exp(-\frac{\Delta G^\circ_{a,b} - \Delta G_{\text{bind,R}} + \Delta\Delta G}{k_BT}) \tag{52}$$

$$w_{b,c;W} = w_{c,b;W} \exp(-\frac{\Delta G^\circ_{b,c} + \Delta G_{\text{bind,W}}}{k_BT}) = w_{c,b;W} \exp(-\frac{\Delta G^\circ_{b,c} + \Delta G_{\text{bind,R}} - \Delta\Delta G}{k_BT}). \tag{53}$$

Here, $w_{a,b;R}$ is the reaction rate constant for the right a $\rightarrow$ b transition, for example. By inspecting Eq. (52) and Eq. (53), we observe that $\Delta\Delta G$ increases the substrate binding rate of right substrates, but decreases the right product unbinding rate.

Indeed, implementing the Sabatier tradeoff for this selective reaction yields the diagnostic 'volcano plots' that recover rate tradeoffs between substrate binding and product release (Fig. S12C). The static turnover constraint for the right pathway $J^*_{tot,R}$ is greater than the wrong pathway constraint $J^*_{tot,W}$, but the optimal binding energy $\Delta G^*_{bind}$ is the same for both pathways. In the following section, we explain and derive this behavior.

**A. Analytical justifications for the five-state model.** Here, we provide analytical arguments for the selectivity, volcano peak position, and volcano peak height in Figure S12C.

We consider a simplified version of the three-state model,

$$a \underset{1}{\overset{w_{1\alpha}}{\rightleftharpoons}} b_\alpha \underset{1}{\overset{w_{2\alpha}}{\rightleftharpoons}} c_\alpha \xrightarrow{w_{\text{absorption}}} a, \tag{54}$$

where $\alpha$ labels the substrate, $a$ is the free enzyme, $b_\alpha$ is the enzyme-bound intermediate, and $c_\alpha$ is the product state. The rate $w_{\text{absorption}}$ removes product and resets the enzyme. We work throughout in the limit $w_{\text{absorption}} \gg 1$, as in the simulations, so that $c_\alpha$ is short-lived.

We use $\alpha = R$ for the right substrate and $\alpha = W$ for the wrong substrate. The two substrates have different kinetic properties but the same total reaction free energy. We first consider each substrate independently and then allow them to compete for a common free enzyme.

$$w_{1\alpha}(\varepsilon) = \exp\left[-\frac{\Delta G^{\circ}_{ab,\alpha} - \Delta G_{\text{bind}}}{k_B T}\right], \qquad w_{2\alpha}(\varepsilon) = \exp\left[-\frac{\Delta G^{\circ}_{bc,\alpha} + \Delta G_{\text{bind}}}{k_B T}\right]. \tag{55}$$

Below, $\varepsilon$ is shorthand for the binding energy $\Delta G_{\text{bind}}$.

### A.1. Defining right and wrong substrates.

We see that this simplified model is equivalent to setting $w_{c,b} = w_{b,a} = 1$ in the three-state model. Therefore, substituting into Eq. (14) and Eq. (17),

$$J^{(\text{three-state})}_{\alpha,\max} = \frac{m_\alpha^2}{1 + 2m_\alpha}, \tag{56}$$

$$w_{1\alpha} = w_{2\alpha} = \sqrt{\exp\left[-\frac{\Delta G^{\circ}_{ab,\alpha} + \Delta G^{\circ}_{bc,\alpha}}{k_B T}\right]} = m_\alpha, \tag{57}$$

$$\Delta G^{*}_{\text{bind}} = \frac{\Delta G^{\circ}_{ab,\alpha} - \Delta G^{\circ}_{bc,\alpha}}{2}. \tag{58}$$

In the remainder of this derivation, we further simplify by working in units where $\beta = (k_B T)^{-1} = 1$. We define the recognition-energy difference by

$$\Delta\Delta G = \Delta G^{\circ}_{ab,W} - \Delta G^{\circ}_{ab,R} > 0. \tag{59}$$

The right substrate therefore forms the more stable intermediate (Fig. S12A). Because the reverse rate $b_\alpha \to a$ is fixed, this recognition advantage appears as a larger forward capture rate.

The two reactions are assigned the same total free-energy change,

$$\Delta G^{\circ}_{ab,R} + \Delta G^{\circ}_{bc,R} = \Delta G^{\circ}_{ab,W} + \Delta G^{\circ}_{bc,W}. \tag{60}$$

It follows that

$$\Delta G^{\circ}_{bc,R} - \Delta G^{\circ}_{bc,W} = \Delta\Delta G. \tag{61}$$

At any fixed value of $\Delta G_{\text{bind}}$, the forward rates consequently obey

$$w_{1R} = e^{\Delta\Delta G} w_{1W}, \qquad w_{2W} = e^{\Delta\Delta G} w_{2R}. \tag{62}$$

The right substrate therefore captures the enzyme more rapidly but proceeds through the second step more slowly. The wrong substrate has the complementary kinetics: it captures the enzyme more slowly but clears its intermediate more rapidly.

The equal-total-energy constraint also gives

$$m_R^2 = w_{1R} w_{2R} = w_{1W} w_{2W} = m_W^2 = K \tag{63}$$

Thus both substrates have the same isolated maximum flux. Their difference lies in the value of $\Delta G_{\text{bind}}$ at which this maximum is reached.

### A.2. Independent substrates have shifted volcanoes.

From Eq. (58)–Eq. (61), the positions of the two isolated volcano peaks satisfy

$$\Delta G^{*}_{\text{bind,W}} - \Delta G^{*}_{\text{bind,R}} = \Delta\Delta G. \tag{64}$$

The wrong substrate has the slower first step, so it requires a larger binding energy $\Delta G_{\text{bind}}$ to balance capture and release. Its isolated volcano is therefore shifted to the right of the right-substrate volcano by $\Delta\Delta G$. Since $m_R^2 = m_W^2$, their heights are identical:

$$J^{(3\text{ state})}_{R,\max} = J^{(3\text{ state})}_{W,\max} = \frac{m^2}{1 + 2m}. \tag{65}$$

The isolated-substrate volcanoes have the same shape and height but are displaced horizontally.

### A.3. Introducing substrate competition using a five-state model.

We now allow the two substrates to compete for one shared free-enzyme state $a$. The network contains $a$, $b_R$, $c_R$, $b_W$, and $c_W$ (Fig. S12B). Enzyme bound to one substrate is unavailable to the other, so each branch suppresses the other through competition for free enzyme.

In the limit of fast product removal, steady state on each branch gives

$$\pi_{b_\alpha} = \frac{w_{1\alpha}}{1 + w_{2\alpha}} \pi_a. \tag{66}$$

Normalization then gives

$$\pi_a = \left[ 1 + \frac{w_{1R}}{1 + w_{2R}} + \frac{w_{1W}}{1 + w_{2W}} \right]^{-1}. \tag{67}$$

The two product fluxes are

$$J_\alpha^{(5\text{ state})} = w_{2\alpha} \pi_{b_\alpha} = \pi_a \frac{w_{1\alpha} w_{2\alpha}}{1 + w_{2\alpha}}. \tag{68}$$

Using Eq. (63), this becomes

$$J_\alpha^{(5\text{ state})} = \pi_a \frac{K}{1 + w_{2\alpha}}. \tag{69}$$

The common factor $\pi_a$ is the crucial new ingredient. If either substrate accumulates in its bound intermediate, the amount of free enzyme decreases and both product fluxes are suppressed.

### A.4. Selectivity under substrate competition.

We define the product selectivity by

$$\eta = \frac{J_R}{J_W}. \tag{70}$$

For equal substrate concentrations, Eq. (69) gives

$$\eta = \frac{1 + w_{2W}}{1 + w_{2R}}. \tag{71}$$

Using $w_{2W} = e^{\Delta\Delta G} w_{2R}$,

$$\eta = \frac{1 + e^{\Delta\Delta G} w_{2R}}{1 + w_{2R}} = 1 + \left( e^{\Delta\Delta G} - 1 \right) \frac{w_{2R}}{1 + w_{2R}}. \tag{72}$$

The selectivity therefore satisfies

$$1 < \eta < e^{\Delta\Delta G}. \tag{73}$$

When $w_{2R} \gg 1$, it approaches the upper bound

$$\eta \approx e^{\Delta\Delta G}. \tag{74}$$

Thus the recognition-energy difference directly sets the largest selectivity attainable in this simple competing-substrate model.

### A.5. Competition effectively aligns both volcanoes.

The effect of competition is easiest to understand by examining the two isolated optima. Consider first the binding energy that would maximize the wrong-substrate flux if $W$ were alone. At this point,

$$w_{1W} = w_{2W} = m. \tag{75}$$

At the same value of $\varepsilon$, the right-substrate rates are

$$w_{1R} = e^{\Delta\Delta G} m, \qquad w_{2R} = e^{-\Delta\Delta G} m. \tag{76}$$

The right branch is therefore strongly capture-dominated:

$$\frac{w_{1R}}{w_{2R}} = e^{2\Delta\Delta G}. \tag{[77]}$$

The relative occupancy of the right-bound intermediate is

$$\frac{p_{b_R}}{p_a} = \frac{e^{\Delta\Delta G} m}{1 + e^{-\Delta\Delta G} m}. \tag{[78]}$$

When $m \gg e^{\Delta\Delta G}$, this becomes

$$\frac{p_{b_R}}{p_a} \approx e^{2\Delta\Delta G}. \tag{[79]}$$

By contrast, the wrong branch remains balanced:

$$\frac{p_{b_W}}{p_a} = \frac{m}{1 + m} \approx 1. \tag{[80]}$$

Thus, even at the binding energy that would be optimal for $W$ in isolation, the right substrate captures the shared enzyme rapidly and accumulates in $b_R$. The resulting depletion of free enzyme prevents the wrong substrate from realizing its isolated optimum. The competition is strongly asymmetric. At the isolated right-substrate optimum,

$$w_{1R} = w_{2R} = m, \tag{[81]}$$

while

$$w_{1W} = e^{-\Delta\Delta G} m, \qquad w_{2W} = e^{\Delta\Delta G} m. \tag{[82]}$$

The corresponding wrong-bound occupancy is

$$\frac{p_{b_W}}{p_a} = \frac{e^{-\Delta\Delta G} m}{1 + e^{\Delta\Delta G} m} \approx e^{-2\Delta\Delta G}. \tag{[83]}$$

Near the right optimum, the wrong substrate therefore occupies very little enzyme and barely perturbs the right-substrate flux. Competition strongly suppresses the isolated wrong-substrate optimum but leaves the right-substrate optimum almost unchanged. This pulls both observed volcanoes toward the right-substrate optimum, recovering the common position of $\Delta G^*_{\text{bind}}$ in Figure S12C.

***A.6. Competition-induced volcano peaks.*** To make this effect quantitative, we define a dimensionless distance from the isolated right-substrate optimum,

$$x = e^{\Delta G_{\text{bind}} - \Delta G^*_{\text{bind}}}. \tag{[84]}$$

The isolated right-substrate optimum is at $x = 1$. Since $\varepsilon^*_W - \varepsilon^*_R = \Delta\Delta G$, the isolated wrong-substrate optimum is at

$$x^*_W = e^{\Delta\Delta G}. \tag{[85]}$$

The 4 rates can be written as

$$\begin{aligned} w_{1R} &= mx, & w_{2R} &= \frac{m}{x}, \\ w_{1W} &= e^{-\Delta\Delta G} mx, & w_{2W} &= e^{\Delta\Delta G} \frac{m}{x}. \end{aligned} \tag{[86]}$$

In the large-rate limit, the relative branch occupancies simplify to

$$\frac{p_{b_R}}{p_a} \approx x^2, \qquad \frac{p_{b_W}}{p_a} \approx e^{-2\Delta\Delta G} x^2. \tag{[87]}$$

The free-enzyme probability is therefore

$$p_a \approx \frac{1}{1 + \left(1 + e^{-2\Delta\Delta G}\right) x^2}. \tag{88}$$

The two product fluxes become

$$J_R^{(5\text{ state})} \approx \frac{mx}{1 + \left(1 + e^{-2\Delta\Delta G}\right) x^2}, \qquad J_W^{(5\text{ state})} \approx e^{-\Delta\Delta G} \frac{mx}{1 + \left(1 + e^{-2\Delta\Delta G}\right) x^2}. \tag{89}$$

The two competing fluxes now have exactly the same dependence on $x$. They differ only by the constant factor

$$\frac{J_W^{(5\text{ state})}}{J_R^{(5\text{ state})}} \approx e^{-\Delta\Delta G}. \tag{90}$$

Both volcanoes therefore peak at

$$x^*_{\text{comp}} = \frac{1}{\sqrt{1 + e^{-2\Delta\Delta G}}}. \tag{91}$$

For an appreciable recognition-energy difference, this lies very close to the isolated right-substrate optimum $x = 1$. It is shifted only slightly to its left. The corresponding peak heights are

$$J_{R,\text{max}}^{(5\text{ state})} \approx \frac{m}{2\sqrt{1 + e^{-2\Delta\Delta G}}}, \qquad J_{W,\text{max}}^{(5\text{ state})} \approx e^{-\Delta\Delta G} \frac{m}{2\sqrt{1 + e^{-2\Delta\Delta G}}}. \tag{92}$$

Their ratio is

$$\eta_{\text{max}}^{\text{stat}} = \frac{J_{R,\text{max}}^{(5\text{ state})}}{J_{W,\text{max}}^{(5\text{ state})}} \approx e^{\Delta\Delta G}. \tag{93}$$

The five-state model therefore predicts that competition nearly aligns the two observed volcanoes with the isolated right-substrate optimum, while suppressing the wrong-substrate peak by the recognition factor $e^{\Delta\Delta G}$.

***A.7. Limits on static enzymes.*** The earlier calculations give us two natural static limits for the competing five-state enzyme. These answer two separate questions: how fast can the right substrate be processed when both substrates are present, and how selective can the enzyme be?

The first is the largest right-product flux that can be obtained by tuning a single static binding energy:

$$J_{R,\text{max}}^{\text{stat}} = \max_{\varepsilon} J_R^{(5\text{ state})}(\varepsilon). \tag{94}$$

Using the common-volcano expression derived above, the large-rate limit gives

$$J_{R,\text{max}}^{\text{stat}} \approx \frac{m}{2\sqrt{1 + e^{-2\Delta\Delta G}}}. \tag{95}$$

For the parameters of our simulations ($m = e^3$, $\Delta\Delta G = 1\ k_BT$) the exact maximum is 9.19 $s^{-1}$, 2.5% below this large-rate estimate. This is the appropriate static speed benchmark because it already includes competition with the wrong substrate. It is also useful to compare this limit with the isolated three-state enzyme. Competition can only decrease the free-enzyme probability, so $J_R^{(5\text{ state})}(\varepsilon) \leq J_R^{(3\text{ state})}(\varepsilon)$ for every value of $\varepsilon$. Therefore,

$$J_{R,\text{max}}^{\text{stat}} \leq \frac{m^2}{1 + 2m} < \frac{m}{2}. \tag{96}$$

The second limit is the largest selectivity supplied by the recognition-energy difference. In the competing five-state model,

$$\eta^{\text{stat}} = \frac{1 + e^{\Delta\Delta G} w_{2R}}{1 + w_{2R}} \leq e^{\Delta\Delta G} = \eta_{\text{max}}^{\text{stat}}. \tag{97}$$

These two limits occur in different kinetic regimes. Maximum right-product speed is obtained near the common Sabatier optimum, where capture and release are balanced. Maximum selectivity is approached in a slower regime where $w_{2R}$ is large. A static enzyme therefore cannot, in general, maximize right-product speed and selectivity at the same value of the binding energy.

# 9. 10-state models

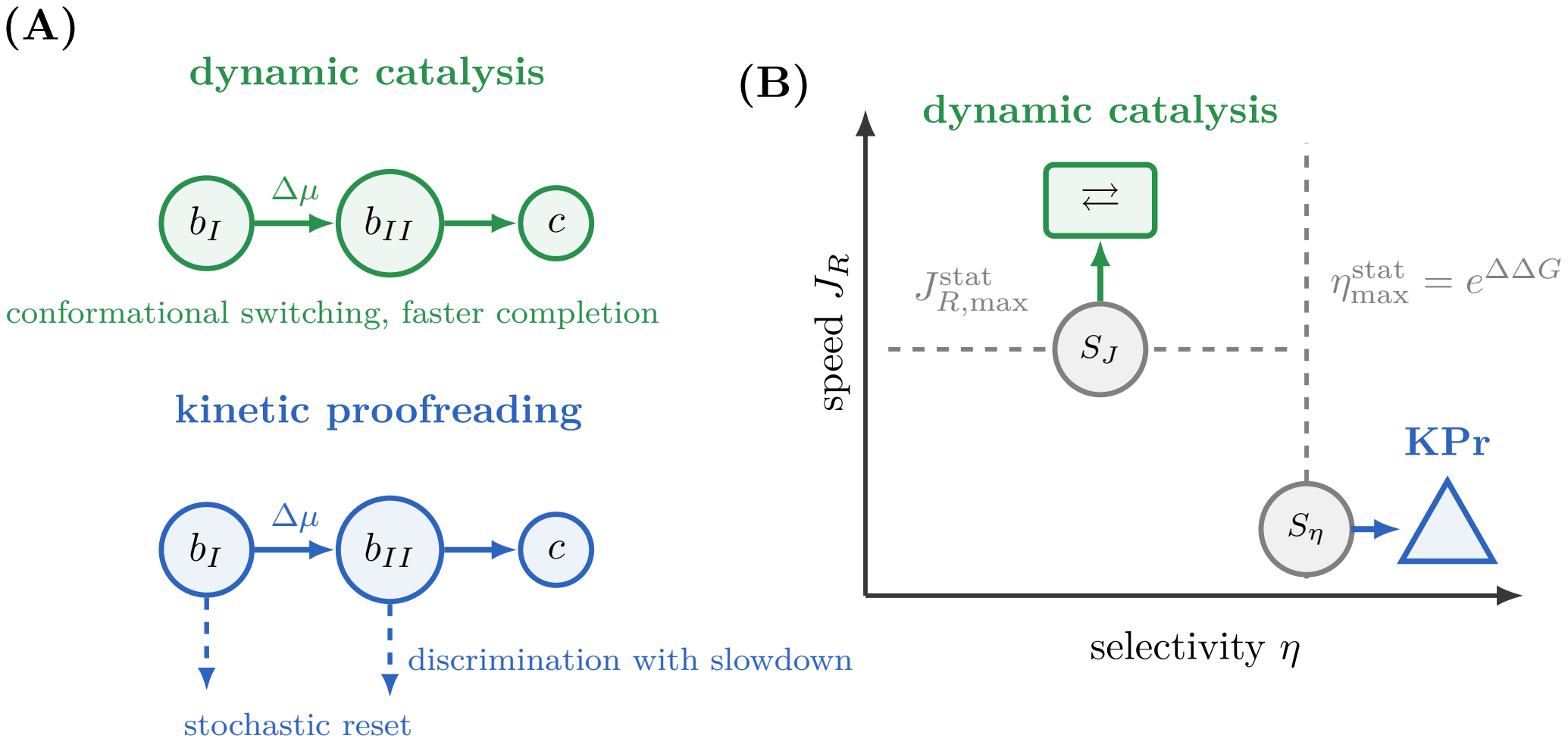

**Fig. S13. Dynamic catalysis and kinetic proofreading use energy for opposite tasks. (A)** Dynamic catalysis uses switching to help a captured substrate reach product. Kinetic proofreading creates discriminatory checkpoints before product formation while allowing substrates to stochastically reset at any step; the wrong substrate resets more rapidly. **(B)** The fastest and most selective static five-state enzymes define separate limits, denoted by $S_J$ and $S_\eta$. Dynamic catalysis can exceed the maximum static speed $J_{R,\max}^{\text{stat}}$ while remaining below the recognition limit $e^{\Delta\Delta G}$. Kinetic proofreading can exceed the static selectivity limit, but only at reduced speed.

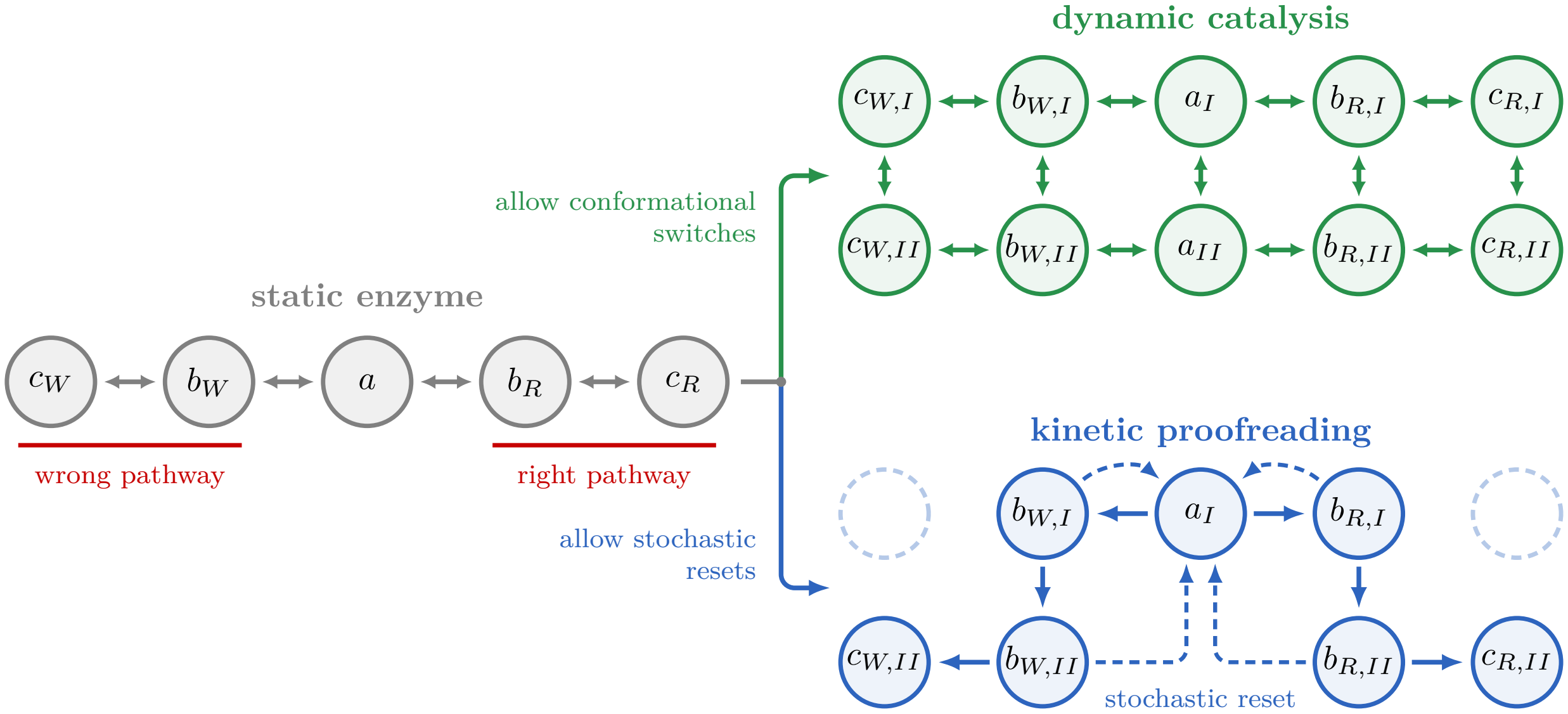

**Fig. S14. Mutating a catalyst subject to the Sabatier constraint to perform either dynamic catalysis or kinetic proofreading.** We model the “static” enzyme as a Markov chain with a central free-enzyme state with separate wrong and right reaction pathways. Allowing conformational switches duplicates this architecture across two layers and creates dynamic catalysis. Introducing substrate-dependent stochastic resets and mandatory checkpoints (in the form of an irreversible switch) creates a scheme akin to kinetic proofreading. This scheme allows substrates to reset to the free enzyme before product formation, which increases selectivity while reducing speed.

In Section 3C, we calculated how switching between complementary conformations can increase speed in a simplified setting. However, it neglected the competition between the right and wrong substrates which is essential to measure selectivity. We now include in this model both substrates and their competition for a common free enzyme. As in the previous section, we assume that $\beta = (k_B T)^{-1} = 1$. It will be convenient to define the following quantities:

$$\lambda = e^{\Delta\Delta G}, \quad \text{and} \quad u = m e^{\Delta\varepsilon}. \tag{98}$$

**A. Dynamic catalysis ten-state model.** We begin with an analytical, simplified model of a dynamic catalyst. Assume that the catalyst undergoes the following reaction scheme (Fig. S13),

$$
\begin{array}{ccccccccc}
a & \underset{q}{\overset{w_{1\alpha}}{\rightleftharpoons}} & b_{\alpha I} & \xrightarrow{w_+} & b_{\alpha II} & \xrightarrow{w_{2\alpha}} & c_\alpha & \xrightarrow{w_{\text{absorption}}} & a \\
& & & & {\scriptstyle q}\Big\downarrow & & & & \\
& & & & a & & & &
\end{array}
\tag*{[99]}
$$

In an ideal dynamic catalyst, conformation $I$ enables fast capture and conformation $II$ enables fast completion. The effective forward rates for the right substrate are

$$w_{1R} = u, \qquad w_{2R} = u. \tag*{[100]}$$

The binding energy difference between right and wrong substrates $\Delta\Delta G$ allows us to easily compute the kinetic rates for the wrong substrate as

$$w_{1W} = \frac{u}{\lambda}, \qquad w_{2W} = \lambda u. \tag*{[101]}$$

Just like before, the right substrate captures the enzyme faster, while the wrong substrate completes the reaction faster once the enzyme is bound. For simplicity, we assume a common off-rate $q$ from the bound complex $b_\alpha$. In the units used in the static model, $q = 1$, but we keep it explicit here for generality. After a conformational switch, substrate $\alpha$ either forms product at rate $w_{2\alpha}$ or returns to the free-enzyme pool at rate $q$. In this model, in the limit of fast switching ($w_+ \gg u, q$), steady state gives

$$\pi_{b_R} = \frac{u}{u+q}\pi_a, \qquad \pi_{b_W} = \frac{u/\lambda}{\lambda u+q}\pi_a, \tag*{[102]}$$

where we can compute (as before, see Eq. (67)) that the free-enzyme probability is

$$\pi_a = \left[1 + \frac{u}{u+q} + \frac{u/\lambda}{\lambda u+q}\right]^{-1}. \tag*{[103]}$$

The two product fluxes are therefore

$$J_R^{\text{dyn}} = \pi_a \frac{u^2}{u+q}, \qquad J_W^{\text{dyn}} = \pi_a \frac{u^2}{\lambda u+q}. \tag*{[104]}$$

These expressions show how dynamic catalysis can exceed the static speed limit in the presence of substrate competition. To see this, consider the limit where the forward rates are large $u \gg q$ (this is true for sufficiently large $\Delta\varepsilon$). In this limit, the right-product flux is

$$J_R^{\text{dyn}} \approx \frac{u}{2+\lambda^{-2}} = \frac{me^{\Delta\varepsilon}}{2+\lambda^{-2}}. \tag*{[105]}$$

Using the static speed limit estimate $J_{R,\text{max}}^{\text{stat}}$ in Eq. (95), the speedup is

$$\bar{v}_R^{\text{DC}} = \frac{J_R^{\text{dyn}}}{J_{R,\text{max}}^{\text{stat}}} \approx \frac{2\sqrt{1+\lambda^{-2}}}{2+\lambda^{-2}} e^{\Delta\varepsilon}. \tag*{[106]}$$

For large $\lambda \gg 1$, the prefactor is close to 1, so one can see that the dynamic speedup grows approximately as $e^{\Delta\varepsilon}$. This is the fast-switching limit of an idealised scheme; in the simulations of Fig. S16, where both switching rates are capped at $10^2\ s^{-1}$, the largest speed-up is 2.9.

To compute selectivity, we can also directly use Eq. (104):

$$\eta_{\text{dyn}} = \frac{J_R^{\text{dyn}}}{J_W^{\text{dyn}}} = \frac{\lambda u + q}{u + q}. \tag{107}$$

Equivalently,

$$\eta_{\text{dyn}} = 1 + (\lambda - 1)\,\frac{u}{u + q}. \tag{108}$$

This equation immediately shows that the dynamic selectivity $\eta_{\text{dyn}}$ is larger than 1, which means that dynamic catalysis still promotes the right substrate over the wrong substrate. But comparing with the static selectivity limit $\eta_{\text{max}}^{\text{stat}}$ from Eq. (97), we also see that the dynamic selectivity remains below the maximum static selectivity, that is

$$1 < \eta_{\text{dyn}} < \lambda = e^{\Delta\Delta G} = \eta_{\text{max}}^{\text{stat}}. \tag{109}$$

Thus speed and selectivity can increase together as the dynamic catalyst becomes faster. However, selectivity cannot exceed the static selectivity limit.

The loss of selectivity comes from the faster final step of the wrong substrate. At finite $u$, a captured wrong substrate is more likely to finish before dissociating. When $u \gg q$, both substrates complete with probability close to one, this downstream advantage disappears, and the product ratio approaches the original capture discrimination $e^{\Delta\Delta G}$.

**B. Kinetic proofreading can overcome selectivity limits at the cost of speed.** The static selectivity limit above follows because, after capture, the dynamics contain no additional decision that favors the right substrate. Kinetic proofreading overcomes this bound by forcing every product-forming trajectory through one or more bound states from which the substrate can stochastically reset before product is formed (Fig. S14).

To see how a kinetic proofreading network can affect selectivity and speed, we consider a seven-state extension (or “mutation”) of the static model (Fig. S14). Each substrate binds only in conformation $I$, crosses an energy-driven, irreversible transition to conformation $II$, and then undergoes the final product-forming step:

$$a \xrightarrow{w_{1\alpha}} b_{\alpha I} \xrightarrow{w_+} b_{\alpha II} \xrightarrow{w_{2\alpha}} c_\alpha \xrightarrow{w_{\text{absorption}}} a. \tag{110}$$

The substrate can reset from either bound conformation:

$$b_{\alpha I} \xrightarrow{q_{\alpha I}} a, \qquad b_{\alpha II} \xrightarrow{q_{\alpha II}} a. \tag{111}$$

As before, we work in the limit $w_{\text{absorption}} \gg 1$, so the product state is short-lived. Note that in this “KPr-like” model, there is no direct product-forming route from conformation $I$, and neither can the substrate bind directly into conformation $II$. Every successful turnover must therefore survive two competitions: switching versus reset in conformation $I$, followed by product formation versus reset in conformation $II$.

The initial recognition difference remains in the on-rates:

$$\frac{w_{1R}}{w_{1W}} = e^{\Delta\Delta G}. \tag{112}$$

Following the usual logic of kinetic proofreading, we take the driven switching rate $w_+$ to be the same for the two substrates and place the additional checkpoint discrimination in the reset rates:

$$\frac{q_{WI}}{q_{RI}} = e^{\Delta\Delta G}, \qquad \frac{q_{WII}}{q_{RII}} = e^{\Delta\Delta G}. \tag{113}$$

The reset rates therefore introduce an additional post-binding recognition event. Assigning them the same factor $e^{\Delta\Delta G}$ allows the checkpoint to reuse the recognition scale already present during capture.

A captured substrate must first switch before resetting from conformation $I$. It must then form product before resetting from conformation $II$. Its total probability of reaching product after capture is therefore

$$\Pi_\alpha = \frac{w_+}{w_+ + q_{\alpha I}} \frac{w_{2\alpha}}{w_{2\alpha} + q_{\alpha II}}. \tag{114}$$

The product selectivity is

$$\eta_{\mathrm{KPr}} = \frac{w_{1R}}{w_{1W}} \frac{\Pi_R}{\Pi_W}. \tag{115}$$

Using Eq. (114), this becomes

$$\eta_{\mathrm{KPr}} = e^{\Delta\Delta G} \frac{w_+ + q_{WI}}{w_+ + q_{RI}} \frac{1 + q_{WII}/w_{2W}}{1 + q_{RII}/w_{2R}}. \tag{116}$$

This expression separates 3 sources of discrimination. The first comes from preferential capture of the right substrate. The second comes from preferential survival before the driven switch. The third comes from preferential survival after the switch.

The post-switch checkpoint favors the right substrate only if

$$\frac{q_{WII}}{w_{2W}} > \frac{q_{RII}}{w_{2R}}. \tag{117}$$

Thus, what matters is the interplay between reset and product formation.

Note that this KPr model retains the original Sabatier anticorrelation in the final chemical step, that is,

$$\frac{w_{2W}}{w_{2R}} = e^{\Delta\Delta G}. \tag{118}$$

Writing

$$q_{RI} = q_I, \qquad q_{WI} = e^{\Delta\Delta G} q_I, \tag{119}$$

and

$$q_{RII} = q_{II}, \qquad q_{WII} = e^{\Delta\Delta G} q_{II}, \qquad w_{2R} = w_2, \qquad w_{2W} = e^{\Delta\Delta G} w_2, \tag{120}$$

we find

$$\frac{q_{WII}}{w_{2W}} = \frac{e^{\Delta\Delta G} q_{II}}{e^{\Delta\Delta G} w_2} = \frac{q_{II}}{w_2} = \frac{q_{RII}}{w_{2R}}. \tag{121}$$

The faster reset of the wrong substrate is therefore exactly balanced by its faster product-forming step. The reset after the checkpoint does not add another factor of selectivity under the Sabatier tradeoff. Eq. (116) consequently reduces to

$$\eta_{\mathrm{KPr}} = e^{\Delta\Delta G} \frac{w_+ + e^{\Delta\Delta G} q_I}{w_+ + q_I}. \tag{122}$$

This expression has a simple interpretation in the limit where proofreading is strong enough and switching is comparatively slow, i.e.,

$$w_+ \ll q_I. \tag{123}$$

In this limit, both substrates would usually reset before switching, but the wrong substrate would reset more rapidly. Eq. (122) becomes

$$\eta_{\mathrm{KPr}} \approx e^{2\Delta\Delta G} > \eta_{\mathrm{max}}^{\mathrm{stat}} = e^{\Delta\Delta G}. \tag{124}$$

Thus selectivity can be viewed as being composed of two factors of $e^{\Delta\Delta G}$, multiplied with each other. The first comes from preferential capture of the right substrate, as in the static enzyme. The second comes from preferential survival before the mandatory driven switch. For $\Delta\Delta G = 1$, one additional discriminatory checkpoint therefore raises the selectivity scale from $e$ to $e^2$.

Note that the reset from conformation $II$ does not further increase selectivity under the Sabatier tradeoff. It does, however, add another speed cost. In the limit $w_{absorption} \gg 1$, using the same steady-state argument as before, we find

$$\pi_{b_{\alpha I}} = \frac{w_{1\alpha}}{w_+ + q_{\alpha I}} \pi_a, \qquad \pi_{b_{\alpha II}} = \frac{w_{1\alpha} w_+}{(w_+ + q_{\alpha I})(w_{2\alpha} + q_{\alpha II})} \pi_a, \tag{125}$$

where the free-enzyme probability is therefore

$$\pi_a = \left[ 1 + \sum_{\alpha=R,W} \frac{w_{1\alpha}}{w_+ + q_{\alpha I}} + \sum_{\alpha=R,W} \frac{w_{1\alpha} w_+}{(w_+ + q_{\alpha I})(w_{2\alpha} + q_{\alpha II})} \right]^{-1}. \tag{126}$$

And the right-product flux is

$$J_R^{\mathrm{KPr}} = \pi_a w_{1R} \frac{w_+}{w_+ + q_{RI}} \frac{w_{2R}}{w_{2R} + q_{RII}}. \tag{127}$$

The two resettable states therefore multiply the right-product speed by two survival probabilities, each smaller than one. Again, when proofreading is strong,

$$w_+ \ll q_{RI}, \qquad w_{2R} \ll q_{RII}, \tag{128}$$

and the right-product flux becomes

$$J_R^{\mathrm{KPr}} \approx \pi_a w_{1R} \frac{w_+}{q_{RI}} \frac{w_{2R}}{q_{RII}}. \tag{129}$$

Thus, the pre-switch reset supplies the additional selectivity, while both resets reduce speed. Note that even without the post-switch reset (which does not contribute to selectivity), this would be significantly slower than the static five-state enzyme speed limit whenever $q_{RI}$ does not exceed that limit, i.e.,

$$J_R^{\mathrm{KPr}} \ll J_{R,\mathrm{max}}^{\mathrm{stat}}. \tag{130}$$

Thus our KPr-like mutation of the static enzyme is consistent with the basic logic of kinetic proofreading. The driven transition creates a mandatory checkpoint, and reset gives the wrong substrate repeated opportunities to fall off before product is formed. The additional discrimination in the reset rates can increase selectivity from $e^{\Delta\Delta G}$ toward $e^{2\Delta\Delta G}$. The post-transition reset further lowers speed, but its selectivity is cancelled by the faster wrong-substrate product step.

Note that there are two alternate ways to implement kinetic proofreading other than stochastic resets. The first is to have additional checkpoints like the first step that binds the substrate; the second is to have the crossing of the checkpoint discriminate between the two substrates. Both would have increased selectivity by ensuring that to complete the reaction, there are two recognition steps, and led to a similar result: an increase in selectivity at the cost of speed. Furthermore, these alternate choices show that off-rate discrimination is not necessary for kinetic proofreading, but additional discrimination steps are.

**C. Dynamic catalysis and kinetic proofreading as opposite uses of energy.** We are now in a position to state the central difference between dynamic catalysis and kinetic proofreading. Dynamic catalysis uses nonequilibrium driving energy to combine complementary chemical steps. One conformation captures rapidly, while another completes rapidly. This allows the enzyme to exceed the maximum speed $J_{R,\mathrm{max}}^{\mathrm{stat}}$ attainable by the static five-state enzyme. However, if the post-binding dynamics contain no additional decision that favors the right substrate, the same switching cannot amplify the recognition already present during capture.

Kinetic proofreading uses driving energy in a different way. It forces every productive trajectory through resettable bound states before product formation. The pre-switch checkpoint reuses the recognition difference and increases selectivity, while resets from both bound states reduce speed. Thus, dynamic catalysis uses energy to complete reactions more rapidly, while kinetic proofreading uses energy to reject mistakes more reliably.

## D. 10-state model simulations.

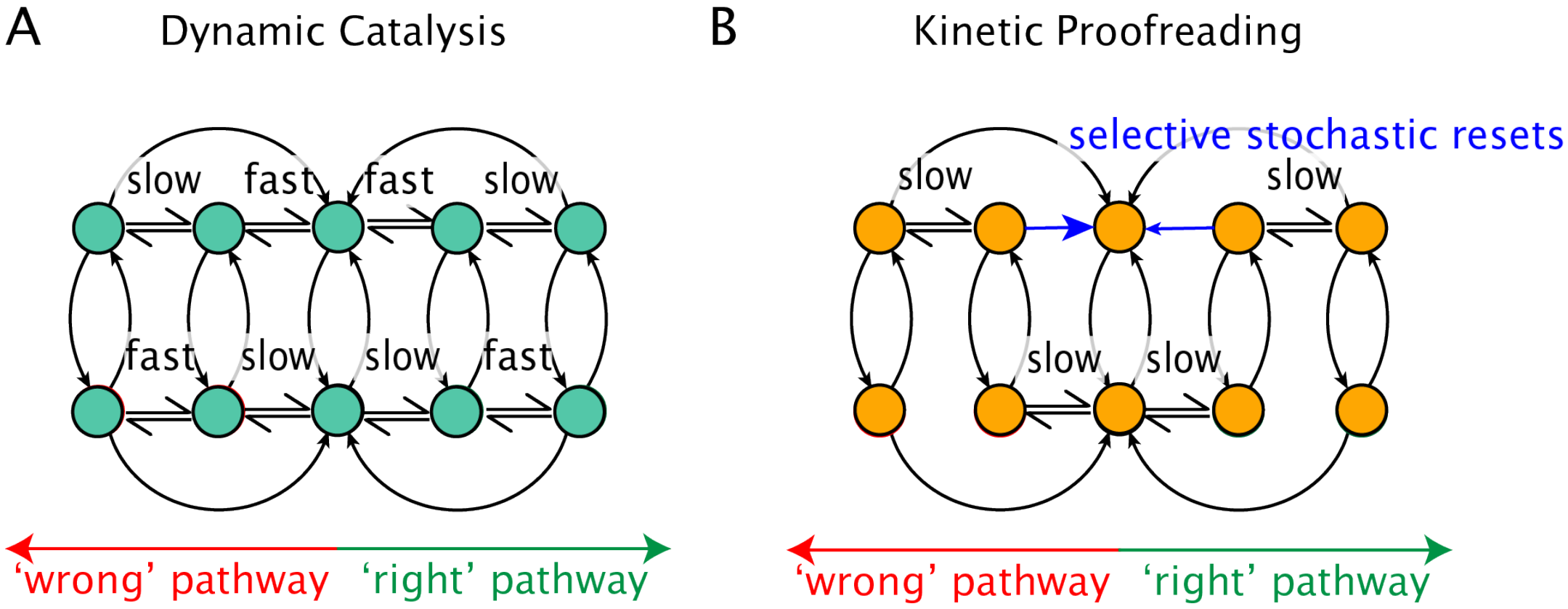

**Fig. S15. Comparable 10-state models of dynamic catalysis and kinetic proofreading.** In both models, trajectories to the right turn over right product, while trajectories to the left turn over incorrect product. As with the six-state model in Section 3, transitions in the upwards and downwards directions are concomitant with energy expenditure. **(A)** In the 10-state model of dynamic catalysis both ‘fast’ and ‘slow’ paths are available to the catalyst. **(B)** Kinetic proofreading, by contrast, restricts trajectories to only ‘slow-slow’ paths to checkpoint reaction progress. In addition, kinetic proofreading requires selectivity-driven stochastic unbinding events preceding energy-driven conformational change (blue arrows). The size of the arrowheads symbolizes that on average, ‘wrong’ trajectories will unbind more often than ‘right’ trajectories.

***D.1. 10-state model implementation.*** Herein, we describe the models used to compare dynamic catalysis and kinetic proofreading. The ten-state network (‘Dynamic catalysis’) used to construct dynamic catalytic phase spaces is in Figure S15A. A similar ten-state model (‘Kinetic proofreading’) that can proofread is shown in Figure S15B. As derived in Section 9B, a proofreading network subject to the Sabatier tradeoff must (i) implement strong checkpointing behavior and (ii) impart extra selectivity beyond the on-rates of binding. Therefore, we adjusted the ten-state proofreading network to (i) eliminate ‘fast’ transitions and (ii) enforce selective unbinding events preceding ATP-driven conformational change (blue arrows in Figure S15B). Given a ‘right pathway’ dissociation rate constant $q_R$ ($1\ s^{-1}$ in all simulations),

$$q_W = q_R \exp(\frac{\Delta\Delta G}{k_B T}). \tag{131}$$

Because we have assumed $\Delta\Delta G$ to be positive in the five-state model (Section 8), we ensure that wrong trajectories are rejected more often than right ones. In the simulated network the substrate binds in the weakly binding conformation, the switch is reversible with both rates sampled, and the resets act only in the binding conformation, in addition to the unit unbinding rate. The selectivity is then bounded by $e^{\Delta\Delta G}(1 + e^{\Delta\Delta G} q_R)/(1 + q_R) = 5.05$ rather than by $e^{2\Delta\Delta G}$.

Finally, we define the right product speed-up, $\bar{v}_R$, as the fold-change in turnover under dynamic operation versus the volcano maximum. Using the terminology of the previous section,

$$\bar{v}_R = \frac{J_R^{\text{dyn}}}{J_{R,max}^{\text{stat}}}. \tag{132}$$

***D.2. 10-state model results.*** We rely on the matrix tree theorem (Section 5) to calculate the 10 state model’s cycles (Figure S8). As mentioned in the main text, boundary finding algorithms were performed to construct the $(\bar{v}_R, \bar{q})$, $(\bar{v}_R, \eta)$, $(\bar{q}, \eta)$, $(\bar{v}_R, \Delta W)$ and $(\eta, \Delta W)$ phase spaces. In Figure S16, we reproduce phase portraits with the full dataset from these simulations. As a control, we verified that (i) in the absence of discrimination ($\Delta\Delta G_{bind} = 0$), $\eta = 1$ in all simulations (data not shown), and (ii) the $(\bar{v}_R, \bar{q})$ phase space in Figure S16A for the ten-state dynamic catalyst behaved similarly to the six-state $(\bar{v}, \bar{q})$ phase space in Figure S9A.

Across all our plots in Figure S16, conserved phase boundaries emerged from the parameter search, suggesting that the boundaries of the phase shapes are limiting behavior of the 10-state model over the sampled parameter ranges (the largest speed-ups sit at the upper limit of the sampled switching rates).

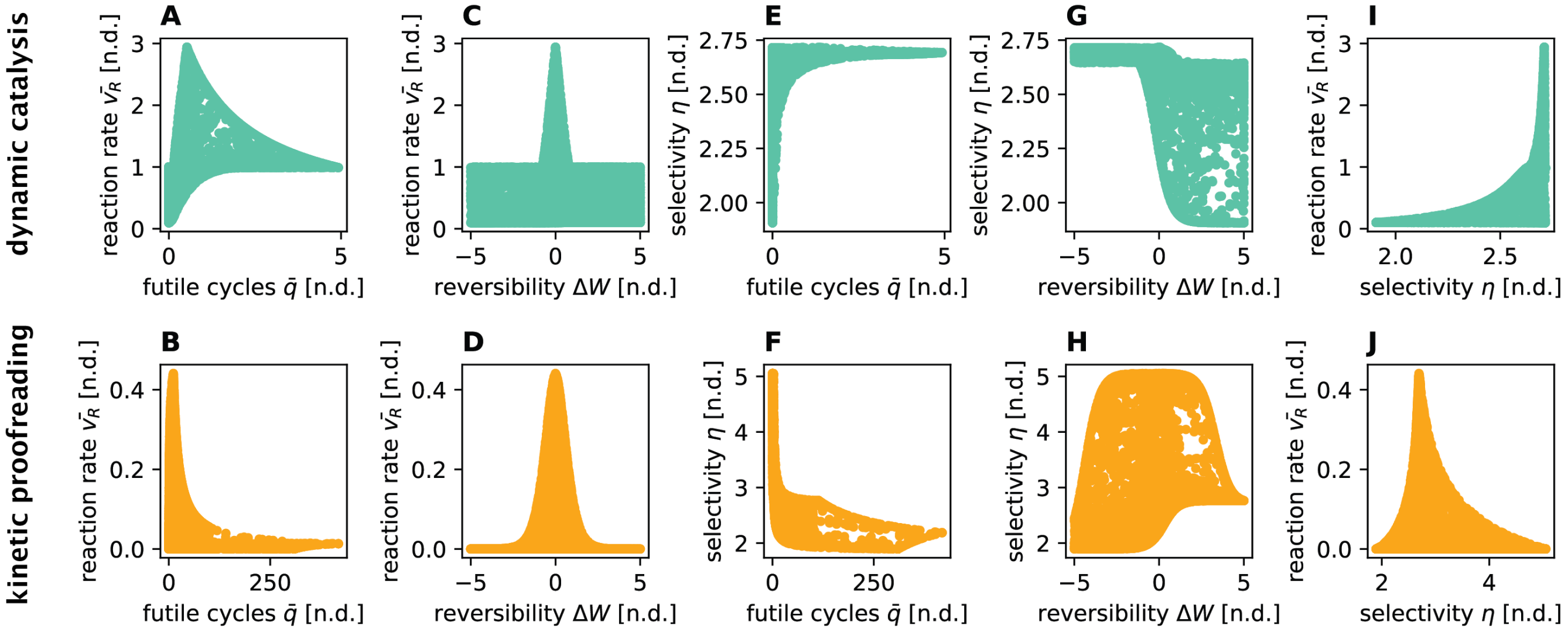

**Fig. S16. Dynamic catalysis and kinetic proofreading achieve qualitatively different phase spaces.** Plots of **(A), (B)** speed-futile cycling $(\bar{v}_R, \bar{q})$, **(C), (D)** speed-reversibility $(\bar{v}_R, \Delta W)$, **(E), (F)** selectivity-futile cycling $(\eta, \bar{q})$, **(G), (H)** selectivity-reversibility $(\eta, \Delta W)$, and **(I), (J)** speed-selectivity $(\bar{v}_R, \eta)$ phase spaces for dynamic catalysis and kinetic proofreading, respectively. **(I)** and **(J)** are reproduced in main text Figure 6. For all simulations, $w_{I,II}, w_{II,I}$ were sampled from $[10^{-3}, 10^2]\ s^{-1}$ and $\epsilon$ was sampled from $[0, 3]\ k_BT$, $\Delta G^{\circ}_{\text{reaction}} = -6k_BT$, and $\Delta\Delta G = 1k_BT$. The reversibility axis shows $\log_{10}(w_{II,I}/w_{I,II})$.

Additionally, we found that across phase plots, dynamic catalytic speed limits exceeded kinetic proofreading speed limits ($\bar{v}_{R,\max}^{\text{DC}} > \bar{v}_{R,\max}^{\text{KPr}}$). Similarly, kinetic proofreading models outperformed dynamic catalysts in selectivity; $\eta_{\max}^{\text{KPr}} > \eta_{\max}^{\text{DC}}$.